\documentclass[conference,compsoc]{IEEEtran}

\PassOptionsToPackage{hyphens}{url}
\PassOptionsToPackage{breaklinks,colorlinks}{hyperref}
\PassOptionsToPackage{dvipsnames}{xcolor}
\usepackage[nocompress]{cite}

\usepackage{hyperref}
\hypersetup{citecolor=blue,linkcolor=blue}
\usepackage{amsmath,amsopn,amssymb}
\usepackage{endnotes,microtype,xspace,graphicx,fancyvrb,multirow}
\usepackage{booktabs,colortbl}
\usepackage{array,underscore,relsize}
\usepackage[T1]{fontenc}

\usepackage{fp}
\usepackage{siunitx}

\usepackage{fvextra}

\usepackage{balance}

\newcommand{\sys}{\mbox{\textsc{Hyenas}}\xspace}

\newcommand{\cc}[1]{\mbox{\smaller[0.5]\texttt{#1}}}
\newcommand{\sysNoEnrich}{\mbox{\textsc{Hyenas}\textsubscript{no-enrich}}\xspace}

\newcommand{\prepare}{\cc{Prepare}\xspace}
\newcommand{\scan}{\cc{Scan}\xspace}
\newcommand{\validate}{\cc{Validate}\xspace}
\newcommand{\prove}{\cc{Prove}\xspace}
\newcommand{\schedule}{\cc{Schedule}\xspace}

\newcommand{\scopeResolutionAgent}{\cc{Scope Resolver}\xspace}
\newcommand{\repoSummaryAgent}{\cc{Repo Summarizer}\xspace}
\newcommand{\priorVulnAgent}{\cc{Prior-Vuln Collector}\xspace}
\newcommand{\threatModelAgent}{\cc{Threat Modeler}\xspace}

\newcommand{\codeEnrichmentAgent}{\cc{Code Enricher}\xspace}
\newcommand{\auditDispatchAgent}{\cc{Audit Dispatcher}\xspace}
\newcommand{\generalAuditAgent}{\cc{General Auditor}\xspace}
\newcommand{\invariantInferenceAgent}{\cc{Invariant Inferencer}\xspace}
\newcommand{\variantAuditAgent}{\cc{Variant Auditor}\xspace}
\newcommand{\specializedAuditAgents}{\cc{Specialized Auditors}\xspace}

\newcommand{\staticValidateAgent}{\cc{Static Validator}\xspace}

\newcommand{\functionRankingAgent}{\cc{Function Ranker}\xspace}
\newcommand{\taskScheduler}{\cc{Task Scheduler}\xspace}
\newcommand{\oracleRanker}{\ensuremath{\mathrm{Oracle}_{\mathrm{ranker}}}\xspace}
\newcommand{\oracleAll}{\ensuremath{\mathrm{Oracle}_{\mathrm{all}}}\xspace}

\newcommand{\envBuildingAgent}{\cc{Execution Env Builder}\xspace}
\newcommand{\pocGeneratingAgent}{\cc{PoC Generator}\xspace}

\DeclareRobustCommand{\ourCVE}[1]{%
  \ifdefined\ARXIV #1\else
  \IfStrEqCase{#1}{%
    {CVE-2026-89788}{CVE-2026-OUR1}%
    {CVE-2026-33827}{CVE-2026-OUR2}%
    {CVE-2026-33824}{CVE-2026-OUR3}%
    {CVE-2026-64563}{CVE-2026-OUR4}%
    {CVE-2026-56848}{CVE-2026-OUR5}%
  }[#1]%
  \fi
}

\newcommand{\numCVE}{266\xspace}
\newcommand{\numWindowCVE}{225\xspace}
\newcommand{\numLinuxCVE}{33\xspace}
\newcommand{\numOtherCVE}{8\xspace}
\newcommand{\numSpecialized}{151\xspace}

\fvset{fontsize=\scriptsize,xleftmargin=8pt,numbers=left,numbersep=5pt}

\input{code/fmt}

\def\Snospace~{\S{}}

\newif\ifdraft\drafttrue
\newif\ifnotes\notestrue
\ifdraft\else\notesfalse\fi

\input{glyphtounicode}
\newcolumntype{R}[1]{>{\raggedleft\let\newline\\\arraybackslash\hspace{0pt}}p{#1}}

\usepackage{tikz}

\definecolor{agentFill}{HTML}{D9F99D}
\colorlet{stageFill}{gray!10}
\usetikzlibrary{arrows.meta}
\usetikzlibrary{shapes.geometric}
\usetikzlibrary{calc}

\usepackage{xstring}
\newcommand{\PP}[1]{
\vspace{2px}
\noindent{\bf \IfEndWith{#1}{.}{#1}{#1.}}
}

\newcommand{\PN}[1]{
\vspace{2px}
\noindent{\bf #1}
}

\newcommand{\squishlist}{%
  \begin{itemize}%
  \setlength{\itemsep}{0pt}%
  \setlength{\parsep}{0pt}%
}
\newcommand{\squishend}{\end{itemize}}

\newcommand{\V}{\checkmark}

\gdef\ARXIV{}

\ifdefined\DRAFT
  \usepackage{fancyhdr,lastpage}
\fi

\begin{document}

\title{Hyenas: Scalable Repository-Wide Vulnerability Discovery with Coordinated Agents}

\ifdefined\DRAFT
 \pagestyle{fancyplain}
 \lhead{Rev.~\therev}
 \rhead{\thedate}
 \cfoot{\thepage\ of \pageref{LastPage}}
\fi

\ifdefined\ARXIV
\makeatletter
\def\@IEEEauthorblockconfadjspace{-10pt}
\def\@IEEEauthorblockAtopspace{0pt}
\let\IEEEaftertitletext\@IEEESAVECMDIEEEaftertitletext
\makeatother
\IEEEaftertitletext{\vspace{-11pt}}
\author{%
  \IEEEauthorblockN{%
    HyungSeok Han\textsuperscript{1},
    Dongkwan Kim\textsuperscript{1},
    Eunsoo Kim\textsuperscript{1},
    Yechan Bae\textsuperscript{1},
    Cen Zhang\textsuperscript{1},
    Sarah Fakhoury\textsuperscript{2},\\
    Saikat Chakraborty\textsuperscript{2},
    Xiang Mei\textsuperscript{3},
    Kyle Thompson\textsuperscript{4},
    Nikhil Swamy\textsuperscript{2},
    Taesoo Kim\textsuperscript{1}}
  \IEEEauthorblockA{%
    \textsuperscript{1}Microsoft \quad
    \textsuperscript{2}Microsoft Research \quad
    \textsuperscript{3}Arizona State University \quad
    \textsuperscript{4}University of California San Diego}}
\else
\author{}
\fi

\maketitle

\begin{abstract}
Agentic systems based on large language models (LLMs)
have shown promise in vulnerability discovery.
Extending them to entire repositories, however,
requires examining code from multiple security perspectives,
which raises three questions:
which auditors to run on which code,
how to provide the program context each audit requires,
and how to divide limited resources
between auditing more code and validating vulnerability candidates.
We present Hyenas,
an agentic system for repository-wide vulnerability discovery
with four stages:
\prepare collects the audit scope, threat model,
and historical vulnerabilities;
\scan discovers vulnerability candidates;
and \validate and \prove support them
with static and dynamic validation, respectively.
In \scan, Hyenas selects complementary auditors for each function
and tracks their analyses with function-auditor audit units.
Before auditing,
code enrichment constructs the cross-function context of each function
once and shares it with all auditors and \validate,
letting each focus on its own role
without reconstructing it.
Hyenas interleaves the tasks of this \scan-\validate-\prove funnel
by priority
to balance auditing more code against validating candidates.
We integrated Hyenas into the Windows CI/CD pipeline
and applied it to open-source projects, including the Linux kernel.
Hyenas discovered previously unknown vulnerabilities
that have been assigned \numCVE CVEs,
73.7\% of which are rated critical or high.
Hyenas also achieved a 91\% success rate on CyberGym
and ranked first on the leaderboard as of August 2026.
\end{abstract}

\section{Introduction}
\label{s:intro}

DARPA's AI Cyber Challenge~\cite{darpa2025aixcc} showed
that agentic systems with large language models (LLMs)
can discover and repair vulnerabilities
reachable from given fuzzing harnesses.
The participating teams combined LLMs
with traditional security tools
across multiple stages of their analysis pipelines,
including static analysis, proof-of-concept (PoC) generation,
fuzzing, and patch generation~\cite{zhang:aixcc}.
These results have motivated efforts
to extend such systems
to autonomous vulnerability discovery
across entire repositories.

Prior work has used LLMs
in both static and dynamic analysis
and successfully discovered many vulnerabilities in real-world software.
Static analysis approaches differ in their security perspectives:
some perform general-purpose data-flow analysis~\cite{wang:llmdfa,guo:repoaudit},
while others find variants of historical vulnerabilities~\cite{yang:knighter}
or check domain-specific security requirements~\cite{li:neo,sun:gptscan}.
In dynamic analysis, LLMs have enhanced fuzzing~\cite{yang:kernelgpt,wang:bulbasaur},
concolic execution~\cite{luo:concollmic,tu:cottontail},
and PoC generation
for given target locations or vulnerability reports~\cite{kim:ctxfuzz,zeng:pbfuzz,ullah:cve-genie}.

Despite the success of these LLM-based approaches,
repository-wide vulnerability discovery remains challenging.
Since developers do not know in advance
which kinds of vulnerabilities a repository contains
or where,
its code must be examined from multiple security perspectives.
Doing so with LLM-based auditors raises three questions:
which auditors to run on which code,
how to provide the program context each audit requires,
and how to divide limited resources
between inspecting more code
and validating vulnerability candidates.

\PP{Diverse security perspectives}%
A general LLM-based auditor instructed to find vulnerabilities
may cover a broad range of flaws
but overlook specific types of bugs.
Auditors specialized for such bug types can complement it,
but running all of them on every function is costly.
A vulnerability discovery system must therefore select
auditors for each function
and track audit coverage.

\PP{Cross-function context}%
Auditing a function often requires understanding
not only the function itself
but also its callers and callees.
If each auditor reconstructs this cross-function context on its own,
it divides its limited reasoning
between understanding the code and finding vulnerabilities,
and multiple auditors inspecting the same function
repeat the same analysis.
A vulnerability discovery system must therefore share
the context common to all auditors,
while letting each auditor explore
additional context specific to its perspective.

\PP{Evidence under limited resources}%
To determine whether a vulnerability candidate is a real bug
and to develop a correct patch,
developers need evidence
explaining how the candidate can be triggered
under the threat model.
Static validation provides such evidence
by reasoning about the feasibility of the candidate,
and dynamic validation, where possible,
confirms it with a PoC that triggers the vulnerability.
However, these validations compete with code inspection
for limited resources,
such as LLM budget and time.
A vulnerability discovery system must therefore schedule analyses,
deciding whether to inspect more code
or validate candidates.

In this paper, we present \sys,
an agentic system for repository-wide vulnerability discovery
that addresses these questions.
Given a repository,
\sys organizes its analysis into four stages:
\prepare, \scan, \validate, and \prove.
\prepare provides the audit scope, threat model,
and historical vulnerabilities of the target repository.
\scan discovers vulnerability candidates,
which \validate and \prove support
with static and dynamic validation, respectively.
This \scan--\validate--\prove funnel
progressively narrows the set of candidates
as analysis depth and cost increase.
\sys interleaves these stages by priority
rather than sequentially.

\PP{Complementary auditors}%
To combine diverse security perspectives,
\sys employs three kinds of auditors.
The \generalAuditAgent performs open-ended inspection,
the \variantAuditAgent analyzes variants
of historical vulnerabilities,
and \specializedAuditAgents check
for specific vulnerability classes.
Since applying all of them to every function
would waste analysis on irrelevant classes,
the \auditDispatchAgent selects
only those relevant to each function.
\sys tracks these analyses
with function--auditor pairs as audit units,
exposing which functions have been inspected
from which perspectives
and which remain.
Inspecting the same function from multiple perspectives, however,
repeats much of the same program understanding,
which \sys avoids through code enrichment.

\PP{Code enrichment}%
\sys separates program understanding from auditing.
The \codeEnrichmentAgent constructs the cross-function context
of each function
as the security properties of its security-relevant operations.
For each property,
it records whether the function enforces its requirement,
delegates it to other functions,
violates it,
or leaves it unresolved for lack of evidence.
All auditors and \validate share this context,
so it is constructed once per function.
Auditors can thus focus their reasoning on finding vulnerabilities,
such as missing checks or cross-function inconsistencies,
and explore perspective-specific context only as needed.

\PP{Evidence funnel and scheduling}%
\sys concentrates costly analyses on promising candidates.
For static validation,
\validate uses the cross-function context from code enrichment
and the threat model
to assess the feasibility of each candidate,
filtering out infeasible ones.
For the remaining candidates,
\prove performs dynamic validation
by generating a PoC
and replaying it in a clean environment.
Since this environment depends on the target,
\prove provides it through extensible prover plugins,
currently supporting Docker-based targets, Windows, and the Linux kernel.
To balance these validations against inspecting more code,
\sys schedules \scan, \validate, and \prove tasks
in a shared priority queue.
The \functionRankingAgent assigns scan priorities to functions
based on their security relevance,
and the \taskScheduler prioritizes \validate and \prove tasks
for promising candidates,
allowing these tasks to precede scans of less relevant functions.
As a result, \sys can report these candidates
before repository-wide scanning completes.

We implemented \sys and applied it at scale to real-world software.
In particular, we integrated it into the Windows CI/CD pipeline
for continuous vulnerability discovery.
\sys discovered previously unknown vulnerabilities
that have been assigned \numCVE CVEs,
including \numWindowCVE in Windows
and \numLinuxCVE in the Linux kernel.
All of them have been reported and patched
through responsible disclosure,
and 73.7\% are rated critical or high.
To compare \sys with other systems,
we evaluated it on CyberGym~\cite{wang:cybergym},
where it achieved a 91\% success rate
and ranked first on the leaderboard as of August 2026.
We also experimentally showed
that complementary auditors and code enrichment
improve vulnerability discovery,
and that priority-based scheduling
surfaces vulnerability reports earlier.

Our main contributions are summarized as follows:

\squishlist
  \item We present \sys,
    a system for scalable repository-wide vulnerability discovery
    with coordinated agents
    across \prepare, \scan, \validate, and \prove stages,
    including complementary auditors in \scan.
  \item We introduce code enrichment,
    which constructs cross-function context
    shared by auditors and \validate,
    reducing redundant analysis
    and letting each of them focus on its own role.
  \item We design an evidence funnel
    that advances candidates
    through static validation
    and plugin-based dynamic validation,
    together with priority-based scheduling
    that balances inspection and validation.
  \item Using \sys, we discovered previously unknown vulnerabilities
    that have been assigned \numCVE CVEs,
    including \numWindowCVE in Windows
    and \numLinuxCVE in the Linux kernel,
    and achieved a 91\% success rate on CyberGym.
\squishend

\section{Background}
\label{s:background:llm}

In this section,
we review LLM-based static vulnerability discovery,
LLM-based PoC generation,
and the cyber reasoning systems of AIxCC,
and compare each with \sys.

\subsection{LLM-Based Static Vulnerability Discovery}
\PP{General-purpose analysis}%
Recent approaches find vulnerabilities
through LLM-based program analysis.
LLMDFA~\cite{wang:llmdfa} performs
compilation-free data-flow analysis
from given source and sink specifications,
decomposing it into LLM subtasks
to mitigate hallucinations.
RepoAudit~\cite{guo:repoaudit} uses LLMs
to audit a repository
under a given bug description,
analyzing data flows on demand
and validating bug candidates
against path conditions.
IRIS~\cite{li:iris} targets a specific CWE
with a neuro-symbolic approach,
running static taint analysis with LLM-inferred specifications
and filtering its results with LLM-based contextual analysis.
LLMxCPG~\cite{lekssays:llmxcpg} has LLMs generate
code-property-graph queries
that slice vulnerability-relevant code
and then detect vulnerabilities in each slice.

\PP{Variant analysis}%
Other approaches leverage LLMs
to find variants of known vulnerabilities.
KNighter~\cite{yang:knighter} uses LLMs
to synthesize static checkers for the Linux kernel
from bug-fix patches.
BugStone~\cite{wu:bugstone} employs LLM-based static analysis
to find recurring bugs
from a single patched instance.
SpecAuditor~\cite{lin:specauditor} and VulGenie~\cite{chen:vulgenie} derive
audit specifications and Java API security rules,
respectively,
from patches with LLMs
to detect similar bugs and API misuses.
Without patches,
BugAuditor~\cite{lin:bugauditor} infers
the security intent of defensive code with LLMs
and detects inconsistent handling
of the same security-sensitive behavior.

\PP{Domain-specific analysis}%
LLM-based analysis has also been tailored
to domain-specific security requirements.
NEO~\cite{li:neo} uses LLMs with code search
to trace cross-service flows
and detect privilege escalation
in polyglot microservices.
GPTScan~\cite{sun:gptscan} leverages LLMs
to match smart-contract code
against logic-vulnerability scenarios
and confirms the candidates with static analysis.

\PN{\sys.}%
Each of these approaches examines code
from a security perspective,
such as a given bug type,
patterns of known vulnerabilities,
or domain-specific security requirements.
In repository-wide discovery, however,
the kinds of vulnerabilities present are unknown in advance.
\sys therefore combines general, variant, and specialized auditors.
Rather than running every auditor on every function,
the \auditDispatchAgent selects only those relevant to each function.
Moreover, to avoid analyzing the same code repeatedly,
the \codeEnrichmentAgent infers
security properties of each function once
and shares them with all auditors and \validate.

\subsection{LLM-Based PoC Generation}
Given fuzzing harnesses,
recent approaches leverage LLMs
and vulnerability-related context,
such as candidate locations or bug reports,
to generate PoCs.
GONDAR~\cite{fleischer:gondar} identifies Java sinks
with LLM-assisted static analysis.
Its exploration and exploitation agents then cooperate
with a coverage-guided fuzzer
to reach these sinks and satisfy their triggering conditions.
CtxFuzz~\cite{kim:ctxfuzz} pairs an LLM agent with a directed fuzzer,
turning reachability blockers
into targeted mutation scripts.
PBFuzz~\cite{zeng:pbfuzz} combines LLM-based constraint inference
with property-based input generation,
using execution feedback to refine the inferred constraints.
Beyond fuzzing harnesses,
CVE-Genie~\cite{ullah:cve-genie} uses LLM agents
to reconstruct vulnerable environments
and generate PoCs
from CVE information, such as advisories and patches.

\PN{\sys.}%
These approaches build on fuzzing harnesses
or detailed vulnerability information.
However, \prove is given only a repository
and the candidates that \sys has found,
so it must build an execution environment for the target
before it can generate and replay a PoC.
To handle targets that differ widely in how they are built and run,
\prove delegates this work to target-specific prover plugins.
Because building environments and PoCs is costly,
\prove considers only candidates
that \validate has statically validated.

\subsection{AIxCC Cyber Reasoning Systems}
DARPA's AIxCC~\cite{darpa2025aixcc} evaluated
cyber reasoning systems (CRSs)
that autonomously discover and patch vulnerabilities
in OSS-Fuzz-based C and Java projects.
The finalist CRSs~\cite{zhang:aixcc} combined LLM-assisted fuzzing
with LLM-based static analysis and PoC generation
similar to those above.
A CRS had to demonstrate each discovered vulnerability
with a proof of vulnerability,
an input that triggers it
through one of the provided fuzzing harnesses,
as reported by a sanitizer.
As a result,
the CRSs could narrow their focus
by filtering out vulnerability candidates
that the harnesses could not reach or sanitizers could not detect.

\PN{\sys.}%
Unlike these CRSs,
which rely on fuzzing harnesses and sanitizers,
\sys derives the audit scope and threat model
of the entire repository
and validates candidates against this threat model.
To confirm a candidate with a PoC,
\prove uses sanitizers where applicable
and otherwise defines a bug oracle
for the expected vulnerable behavior,
such as unauthorized data access via SQL injection.

\section{Overview}
\label{s:overview}

This section describes the architecture of \sys
and then illustrates how it works with a running example.

\begin{figure*}[t]
  \center
  \resizebox{0.965\textwidth}{!}{
\begin{tikzpicture}[
  module/.style={anchor=north west, rectangle, draw, minimum width=4cm, minimum height = 0.5cm, very thick, font=\small, fill=gray!10},
  moduletxt/.style={font = \small},
  smodule/.style={anchor=north, rectangle, draw, minimum width=3cm, minimum height = 0.5cm, very thick, font=\footnotesize, fill=white},
  smoduleLLM/.style={anchor=north, rectangle, draw, minimum width=3cm, minimum height = 0.5cm, very thick, font=\footnotesize, fill=agentFill},
  pModule/.style={module, minimum height=4.47cm},
  psModule/.style={smodule},
  psModuleLLM/.style={smoduleLLM},
  sModule/.style={module, minimum height=4.47cm},
  vModule/.style={module},
  vsModule/.style={smodule},
  vsModuleLLM/.style={smoduleLLM},
  pModule/.style={module, minimum height=4.47cm},
  psModule/.style={smodule},
  psModuleLLM/.style={smoduleLLM},
  pseModuleLLM/.style={smoduleLLM, minimum height = 0.25cm},
  scModule/.style={module},
  scsModule/.style={smodule},
  scsModuleLLM/.style={smoduleLLM},
  queue/.style={anchor=north west, rectangle, draw, minimum width=0.8cm, minimum height = 0.4cm, very thick, font=\tiny, fill=white},
  bmodule/.style={anchor=north west, rectangle, draw, minimum width=9cm, minimum height = 0.5cm, very thick, font=\small, fill=gray!10},
  smoduletxt/.style={font = \footnotesize},
  ssmodule/.style={rectangle, draw, rounded corners = 1mm, thick, font=\scriptsize, align=center, fill=white},
  ssmoduleLLM/.style={ssmodule, fill=agentFill},
  arrow/.style={-{Latex[length=1.5mm, width=1.5mm]}, thick},
  arrowBig/.style={-{Latex[length=3mm, width=3mm]}, line width=3pt},
  arrowBigBi/.style={{Latex[length=2.5mm, width=2.5mm]}-{Latex[length=2.5mm, width=2.5mm]}, line width=3pt},
  arrowTxtR/.style={right, font=\scriptsize, pos=0.5, align=left},
  arrowTxtB/.style={right, font=\footnotesize, pos=0.5, align=left},
  db/.style={cylinder, draw, minimum width = 4cm, minimum height = 1.5cm, anchor=north, very thick, shape border rotate=90, shape aspect=.90, font=\small, fill=gray!10}
]
\useasboundingbox (0pt,-164.80325pt) rectangle (555.6285pt,32.31004pt);

\newcommand*{\xa}{0}
\newcommand*{\xb}{5}
\newcommand*{\xc}{10}
\newcommand*{\xd}{15}

\newcommand*{\ya}{-0.35}
\newcommand*{\yb}{-3.12}
\newcommand*{\yInitGap}{-0.55}
\newcommand*{\yGap}{-0.8}

\node[pModule] at (\xa, \ya) (prepare) {};
\node[moduletxt, below] at (prepare.north) {\textsc{\textbf{Prepare}}};
\newdimen\xPrepare
\pgfextractx{\xPrepare}{\pgfpointanchor{prepare}{north}};

\node[psModuleLLM] at (\xPrepare, \ya+\yInitGap) (scopeResolver){\scopeResolutionAgent};
\node[psModule] at (\xPrepare, \ya+\yInitGap+\yGap) (dbBuilder) {\cc{Function DB Builder}};
\node[psModuleLLM] at (\xPrepare, \ya+\yInitGap+2*\yGap) (repoSummary) {\repoSummaryAgent};
\node[psModuleLLM] at (\xPrepare, \ya+\yInitGap+3*\yGap) (priorVuln) {\priorVulnAgent};
\node[psModuleLLM] at (\xPrepare, \ya+\yInitGap+4*\yGap) (threatModel) {\threatModelAgent};
\draw[arrow] (scopeResolver) -> (dbBuilder);
\draw[arrow] (dbBuilder) -> (repoSummary);
\draw[arrow] (repoSummary) -> (priorVuln);
\draw[arrow] (priorVuln) -> (threatModel);

\node[sModule] at (\xb, \ya) (scan) {};
\node[moduletxt, below] at (scan.north) {\textsc{\textbf{Scan}}~(\autoref{s:scan})};
\newdimen\xScan
\pgfextractx{\xScan}{\pgfpointanchor{scan}{north}};

\node[smoduleLLM] at (\xScan, \ya+\yInitGap) (enrich) {\codeEnrichmentAgent};
\node[smoduleLLM] at (\xScan, \ya+\yInitGap+\yGap) (dispatch) {\auditDispatchAgent};
\node[smoduleLLM, minimum height = 2cm, minimum width = 3.5cm, dashed, fill=white] at (\xScan, \ya + \yInitGap + 3 * \yGap+0.7) (audit) {};
\node[moduletxt, below, font=\scriptsize] at (\xScan, \ya + \yInitGap + 3 * \yGap + 0.65) {\textbf{\cc{Function-level Auditors}}};
\node[pseModuleLLM] at (\xScan, \ya + \yInitGap - 0.25 + 3 * \yGap+0.4) {\generalAuditAgent};
\node[pseModuleLLM] at (\xScan, \ya + \yInitGap - 0.25 + 3 * \yGap) {\variantAuditAgent};
\node[pseModuleLLM] at (\xScan, \ya + \yInitGap - 0.25 + 3 * \yGap-0.4) {\specializedAuditAgents};

\draw[arrow] (enrich) -> (dispatch);
\draw[arrow] (dispatch) -> (audit);

\node[vModule, minimum height = 1.27cm] at (\xc, \ya) (validate) {};
\node[moduletxt, below] at (validate.north) {\textsc{\textbf{Validate}}};
\newdimen\xValidate
\pgfextractx{\xValidate}{\pgfpointanchor{validate}{north}};
\node[vsModuleLLM] at (\xValidate, \ya+\yInitGap) (staticValidate) {\staticValidateAgent};

\node[pModule] at (\xd, \ya) (prove) {};
\node[moduletxt, below] at (prove.north) {\textsc{\textbf{Prove}~(\autoref{s:prove})}};
\newdimen\xProve
\pgfextractx{\xProve}{\pgfpointanchor{prove}{north}};

\node[psModuleLLM] at (\xProve, \ya+\yInitGap ) (builder) {\envBuildingAgent};
\node[psModuleLLM] at (\xProve, \ya+\yInitGap + \yGap) (pocGen) {\pocGeneratingAgent};
\draw[arrow] (builder) -> (pocGen);

\node[smoduleLLM, minimum height = 2cm, minimum width = 3.5cm, dashed, fill=white] at (\xProve, \ya + \yInitGap + 3 * \yGap+0.7) (provers) {};
\node[moduletxt, below, font=\scriptsize] at (\xProve, \ya + \yInitGap + 3 * \yGap + 0.65) {\textbf{\cc{Prover Plugins}}};
\node[pseModuleLLM] at (\xProve, \ya + \yInitGap - 0.25 + 3 * \yGap+0.4) {\cc{Docker-based Prover}};
\node[pseModuleLLM] at (\xProve, \ya + \yInitGap - 0.25 + 3 * \yGap) {\cc{Windows Prover}};
\node[pseModuleLLM] at (\xProve, \ya + \yInitGap - 0.25 + 3 * \yGap-0.4) {\cc{Linux Kernel Prover}};

\node[scModule, minimum height = 2.07cm] at (\xc, \yb) (schedule) {};
\node[moduletxt, below] at (schedule.north) {\textsc{\textbf{Schedule}~(\autoref{s:schedule})}};
\node[vsModuleLLM] at (\xValidate, \yb+\yInitGap) (ranker) {\functionRankingAgent};
\node[vsModuleLLM, fill=white] at (\xValidate, \yb+\yInitGap + \yGap) (scheduler) {\taskScheduler};
\draw[arrow] (ranker) -> (scheduler);

\newcommand*{\yq}{\yb+0.781}
\newcommand*{\xqGap}{0.8}
\node[queue] at (\xc, \yq) (qfirst){Scan};
\node[moduletxt, anchor=west, font=\scriptsize] at (\xc-0.1, \yq+0.15) {\textbf{Priority Queue}};
\node[queue] at (\xc+\xqGap, \yq) {Scan};
\node[queue] at (\xc+\xqGap*2, \yq) (tvalidate) {Validate};
\node[queue] at (\xc+\xqGap*3, \yq) {Prove};
\node[queue] at (\xc+\xqGap*4, \yq) {...};
\draw[{Latex[length=1.5mm, width=1.5mm]}-{Latex[length=1.5mm, width=1.5mm]}, thick, shorten <=0.8pt] ($(tvalidate.north)+(0,0.369)$) -- (tvalidate.north);
\draw[{Latex[length=1.5mm, width=1.5mm]}-{Latex[length=1.5mm, width=1.5mm]}, thick] (tvalidate.south) -- (schedule.north);

\newcommand*{\margin}{0.5}
\newcommand*{\yBoxA}{\ya + 0.35}
\newcommand*{\yBoxB}{\ya - 4.32 - \margin}
\draw[ultra thick, rounded corners=5pt]
  (\xb - \margin, \yBoxA) -- (\xd+4 + \margin, \yBoxA)
  -- (\xd + 4 + \margin, \yBoxB) -- (\xd - \margin, \yBoxB)
  -- (\xd - \margin, \yBoxB + 3.2) -- (\xc - \margin, \yBoxB + 3.2)
  -- (\xc - \margin, \yBoxB) -- (\xb - \margin, \yBoxB) -- cycle;

\draw[arrowBig] ($(prepare.north) + (0, 1.38)$) -- (prepare.north) node[arrowTxtB, font=\small, right, pos=0.3] {\textbf{Target}\\\textbf{Repository}};
\draw[arrowBig, rounded corners=2pt] (prepare.south) -- (2,-5.74) -- (12,-5.74) -- (schedule.south);
\node[font=\footnotesize, inner sep=1pt, anchor=north east, align=right] at (1.88,-4.89) {Audit Scope\\Function DB};
\node[font=\footnotesize, inner sep=1pt, anchor=north west, align=left] at (2.12,-4.89) {Historical Vuln.\\Threat Model};
\draw[arrowBig] (7,-5.74) -- (7,-5.17);
\shade[left color=gray!8, right color=gray!45] (4.5,1.07) -- (16.95,1.07) -- (16.95,0.7) -- (4.5,0.47) -- cycle;
\draw[very thick] (4.5,1.07) -- (16.95,1.07) -- (16.95,0.7) -- (4.5,0.47) -- cycle;
\draw[white, line width=1.6pt] (6.6,0.544) -- (6.6,1.035);
\draw[white, line width=1.6pt] (11.8,0.640) -- (11.8,1.035);
\draw[white, line width=1.6pt] (16.1,0.719) -- (16.1,1.035);
\node[font=\footnotesize, inner sep=0pt, align=center] at (5.55,0.780) {Functions};
\node[font=\footnotesize, inner sep=0pt, align=center] at (9.2,0.813) {Vulnerability Cand.};
\node[font=\footnotesize, inner sep=0pt, align=center] at (13.95,0.857) {Validated Cand.\ \& Evidence};
\node[font=\footnotesize, inner sep=0pt, align=center] at (16.53,0.881) {PoC};
\draw[-{Latex[length=1.4mm,width=1.8mm]}, line width=2pt] (6.15,0.500) -- (6.15,\ya) node[font=\scriptsize, left, pos=0.27, inner sep=1.5pt] {A function};
\draw[-{Latex[length=1.4mm,width=1.8mm]}, line width=2pt] (7.0,\ya) -- (7.0,0.516);
\draw[-{Latex[length=1.4mm,width=1.8mm]}, line width=2pt] (11.14,0.593) -- (11.14,\ya);
\draw[-{Latex[length=1.4mm,width=1.8mm]}, line width=2pt] (12.5,\ya) -- (12.5,0.618);
\draw[-{Latex[length=1.4mm,width=1.8mm]}, line width=2pt] (15.66,0.676) -- (15.66,\ya);
\draw[-{Latex[length=1.4mm,width=1.8mm]}, line width=2pt] (16.6,\ya) -- (16.6,0.694);
\draw[arrowBig] (16.95,0.885) -- (18.27,0.885) node[moduletxt, below, midway, inner sep=3.5pt] {\textsc{\textbf{Report}}};
\node[font=\small, anchor=west, inner sep=1pt] at (18.29,0.885) {\textbf{Findings}};
\end{tikzpicture}
}
  \caption{Architecture of \sys.
    Green boxes denote AI agents.}
  \label{f:arch}
\end{figure*}
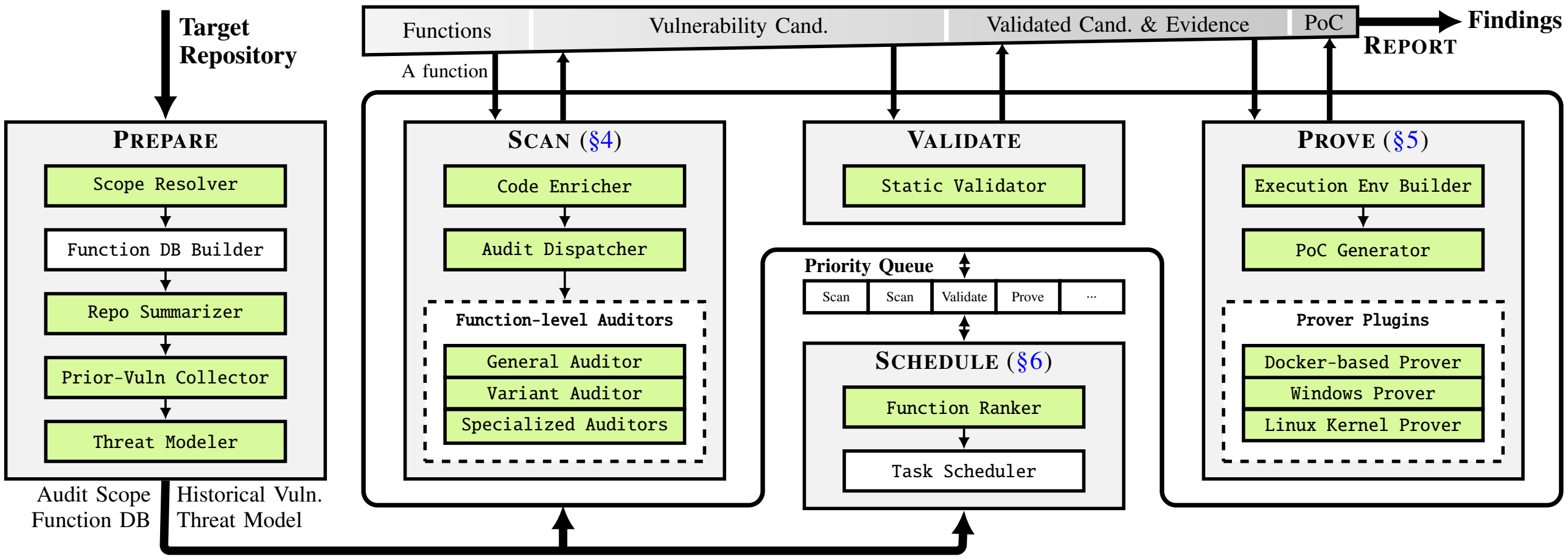

\subsection{Architecture}
\label{s:overview:arch}
\autoref{f:arch} shows the architecture of \sys,
in which green boxes denote LLM-based AI agents.
Given a repository,
\prepare produces the repository-level context that later stages share:
an audit scope, a function database with a call graph,
historical vulnerabilities, and a threat model.
The remaining stages form an evidence funnel.
\scan enriches each function with its cross-function context
and audits it to find vulnerability candidates,
and \validate uses this context
to statically check their feasibility
under the threat model.
When enabled,
\prove confirms statically validated candidates with PoCs.
Once a candidate completes its last validation step,
\cc{Report} deduplicates it
and generates a detailed bug report using LLMs.
Instead of running these stages sequentially,
\schedule interleaves their tasks by priority.

\PP{Prepare}%
This stage collects the repository-level context
that later stages rely on.
The \scopeResolutionAgent first classifies files
as audit targets
or references (e.g., third-party code)
that are read but not audited.
\prepare then builds the function database
by parsing them
to extract functions and their call graph.
Next, the \repoSummaryAgent summarizes
the purpose, structure, key components, and interfaces of the repository.
Using this summary,
the \priorVulnAgent collects historical vulnerabilities
from the Git history and web search.
Finally, the \threatModelAgent constructs a threat model
based on the summary and the collected historical vulnerabilities
while inspecting files on demand.
The threat model identifies
key attack surfaces, trust boundaries, and security concerns.

\PP{Scan}%
This stage finds vulnerability candidates
by auditing each function from multiple security perspectives.
The \codeEnrichmentAgent first constructs
the cross-function context of the function,
recording security properties
as annotations in its enriched code.
The \auditDispatchAgent then dispatches three kinds of auditors:
the \generalAuditAgent and the \variantAuditAgent always
and the \specializedAuditAgents only for applicable vulnerability classes.
Each dispatched auditor identifies candidates
based on this cross-function context
and the repository-level context from \prepare,
inspecting other functions and their enriched code as needed.
For each candidate,
the auditor reports the vulnerable code location,
triggering condition,
and expected vulnerable behavior,
with a confidence of \cc{LIKELY} or \cc{SUSPECT}
(see \autoref{s:scan}).

\PP{Validate}%
This stage statically validates each candidate
to filter out false positives.
Under the threat model,
the \staticValidateAgent checks
whether the vulnerable code is reachable
and whether the triggering condition and the expected vulnerable behavior
are feasible,
inspecting other functions and their enriched code as needed.
It reports its verdict with supporting evidence,
classifying the candidate as
\cc{LIKELY} if the checks strongly support a real vulnerability,
\cc{SUSPECT} if uncertainty remains,
and \cc{UNLIKELY} if the candidate appears to be a false positive.

\PP{Prove}%
This stage dynamically confirms statically validated candidates
with PoCs that reproduce their expected vulnerable behavior.
The \envBuildingAgent first constructs
reusable execution environments for the target repository.
Based on the triggering condition of each candidate
and the supporting evidence from \validate,
the \pocGeneratingAgent then generates a PoC,
executes it in such an environment,
and refines it with execution feedback.
It repeats this process
until a timeout expires or a bug oracle
observes the expected vulnerable behavior
both during generation and in a clean replay.
If the PoC succeeds,
\prove marks the candidate as \cc{CONFIRMED}
and returns a replayable PoC artifact;
otherwise, it keeps the verdict from \validate
while noting no PoC.
Notably, \sys supports target-specific prover plugins,
such as the Docker-based, Windows, and Linux kernel provers
(see \autoref{s:prove}).

\PP{Schedule}%
This component orders \scan, \validate, and \prove tasks
in a single priority queue
to report vulnerabilities as early as possible
under limited resources.
The \functionRankingAgent scores every function
based on the threat model and the function body.
The \taskScheduler then adds a \scan task for each function
with this score as its priority,
a \validate task for each reported candidate,
and, if \prove is enabled,
a \prove task for each \cc{LIKELY} or \cc{SUSPECT} candidate.
Each follow-up task is prioritized by the reported confidence or verdict,
so promising candidates advance through the remaining stages
before the full scan completes
(see \autoref{s:schedule}).

\subsection{Running Example}
\label{s:running-example}

\begin{figure*}[t]
\centering
\input{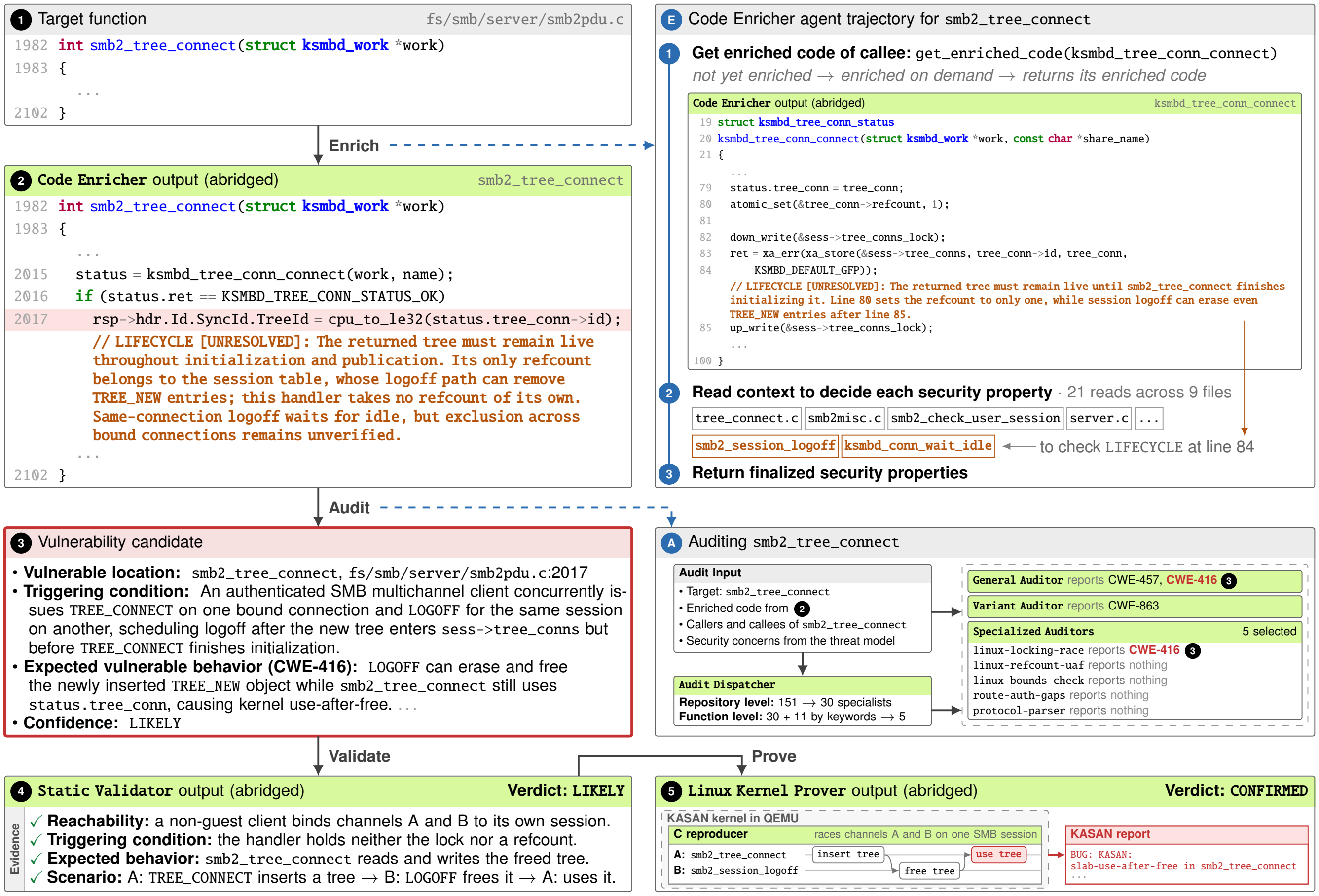}
\caption{A running example of \sys discovering
\ourCVE{CVE-2026-89788},
a use-after-free vulnerability in Linux ksmbd.}
\label{f:example}
\end{figure*}

To illustrate how \sys works,
we describe how it discovered \ourCVE{CVE-2026-89788},
a previously unknown use-after-free
in \cc{smb2\_tree\_connect} of ksmbd,
an SMB server in the Linux kernel.
During tree-connection establishment,
ksmbd inserts a newly allocated tree connection
into the tree-connection table for the session.
The table holds the only refcount on the object,
but \cc{smb2\_tree\_connect} continues to initialize it
without holding the table lock or taking a refcount of its own.
A concurrent logoff of the same session on another bound channel
can remove the entry and drop that refcount,
freeing the object
while \cc{smb2\_tree\_connect} is still using it.
\autoref{f:example} shows how \sys discovered and validated this vulnerability
through enrichment and auditing in \scan,
followed by \validate and \prove.

\PP{Enrich}%
The \codeEnrichmentAgent infers security properties
for \cc{smb2\_tree\_connect}
and produces enriched code
by recording these properties as annotations.
To gather context,
it uses tools to read files, functions,
and the enriched code of other functions.
It first requests
the enriched code of \cc{ksmbd\_tree\_conn\_connect},
one of the callees of the target function.
Because the callee has not yet been enriched,
the agent launches another \codeEnrichmentAgent as a subagent
to enrich it on demand
and receives its enriched code.
The enriched code shows that the callee leaves
a \cc{LIFECYCLE} property \emph{unresolved}:
the returned tree connection must remain live
until \cc{smb2\_tree\_connect} finishes initializing it,
but the callee does not establish this requirement.
Rather than adopting this property as is,
the agent examines \cc{smb2\_session\_logoff}
and \cc{ksmbd\_conn\_wait\_idle}
for any mechanism that protects the object
from concurrent logoff on another bound channel.

As a result, the agent records its own \cc{LIFECYCLE} property
at line 2017 and leaves it \emph{unresolved},
identifying protection against cross-channel logoff
as a remaining question for auditing,
not a confirmed vulnerability.
\autoref{f:example} shows only the code enrichment results
relevant to this vulnerability.

\PP{Audit}%
\sys constructs the audit input
from the enriched code of \cc{smb2\_tree\_connect},
the names of its callers and callees,
and the security concerns from the threat model.
The \auditDispatchAgent first selects
30 of the \numSpecialized specialized auditors
as repository-level candidates.
At the function level,
it adds 11 auditors whose activation keywords match the enriched code.
As shown in \autoref{f:example},
it then uses an LLM to select five specialists
from these 41 candidates
and dispatches them together with
the \generalAuditAgent and the \variantAuditAgent.
As a result, both the \generalAuditAgent and the \cc{linux-locking-race} auditor
report the same use-after-free (CWE-416) vulnerability candidate,
while two unrelated candidates are also reported.

To audit \cc{smb2\_tree\_connect},
the \generalAuditAgent
checks the unresolved \cc{LIFECYCLE} annotation
by inspecting session teardown in \cc{ksmbd\_tree\_conn\_session\_logoff}
and idle waiting in \cc{ksmbd\_conn\_wait\_idle}.
It finds that logoff waits only for requests on its own connection,
leaving tree initialization on another bound channel unprotected.
It therefore reports the use-after-free candidate
at line 2017,
as shown in \autoref{f:example}.
Although the candidate is not yet a confirmed vulnerability,
its \cc{LIKELY} confidence leads the \taskScheduler
to assign high priority to its \validate task.

\PP{Validate}%
The \staticValidateAgent checks
whether the candidate is feasible under the threat model.
For reachability,
it confirms that an authenticated, non-guest client
can bind two SMB3 channels to its own session.
For the triggering condition,
it verifies that \cc{LOGOFF} on the other channel
can free the new tree connection
while \cc{smb2\_tree\_connect} is using it:
\cc{ksmbd\_tree\_conn\_connect} releases \cc{tree\_conns\_lock}
right after publishing it
but takes no refcount for \cc{status.tree\_conn}.
For the expected behavior,
it finds that \cc{smb2\_tree\_connect} then reads and writes
the freed tree connection, starting at line 2017.
Since all three checks pass,
it classifies the candidate as \cc{LIKELY}
with supporting evidence,
giving its \prove task top priority.

\PP{Prove}%
The Linux kernel prover then dynamically confirms the candidate.
It builds a reusable kernel image
with ksmbd and KASAN enabled
and boots it in QEMU.
Based on the evidence from \validate,
it writes a C reproducer
that configures a ksmbd share,
emulating a deployed server,
and then, as an authenticated client,
binds two SMB3 channels to its own session
and races \cc{TREE\_CONNECT} with \cc{LOGOFF}.
As a result, the reproducer triggers
a KASAN slab-use-after-free report in \cc{smb2\_tree\_connect},
even in a clean replay.
\prove therefore marks the candidate as \cc{CONFIRMED}
and returns the C reproducer, the kernel configuration, and the KASAN report
as a replayable PoC artifact.

\section{Scan}
\label{s:scan}

\scan finds vulnerability candidates
in each target function.
The \codeEnrichmentAgent first constructs
the cross-function context of the function
(\autoref{s:enrich}).
Function-level auditors then inspect the function
with this context
and report the candidates
(\autoref{s:scan:auditors}),
while the \auditDispatchAgent selects
auditors to dispatch
from the \generalAuditAgent for any vulnerability class,
the \variantAuditAgent for vulnerability variants,
and the \specializedAuditAgents for specific classes
(\autoref{s:scan:dispatch}).

\subsection{Code Enricher}
\label{s:enrich}
\begin{table}[t]
\centering
\caption{Property tags and the requirements they cover.}
\label{t:enrich-tags}
\resizebox{\columnwidth}{!}{
\footnotesize
\setlength{\aboverulesep}{0pt}
\setlength{\belowrulesep}{0pt}
\setlength{\extrarowheight}{3pt}
\begin{tabular}{@{}>{\raggedright\arraybackslash}p{0.33\columnwidth}
                @{\hspace{5pt}\vrule\hspace{6pt}}
                >{\raggedright\arraybackslash}p{\dimexpr0.67\columnwidth-11.4pt\relax}@{}}
\toprule
Tags & Requirements \\[2pt]
\midrule
\cc{PRECOND}, \cc{INV}, \cc{CONSTRAINT}
  & Preconditions callers must satisfy,
    invariants on object state,
    and resolved value ranges \\[2pt]
\midrule[0.25pt]
\cc{DATA-FLOW}, \cc{INDIRECT}
  & Value propagation across functions
    and indirect-call targets \\[2pt]
\midrule[0.25pt]
\cc{OWNERSHIP}, \cc{LIFECYCLE},
\cc{ALLOC}, \cc{BOUNDS}, \cc{OVERFLOW}
  & Ownership, object lifetime,
    allocation sizes, buffer bounds,
    and integer wraparound \\[2pt]
\midrule[0.25pt]
\cc{LOCK}, \cc{ERRPATH}
  & Locking, reentrancy,
    and error-path cleanup \\[2pt]
\bottomrule
\end{tabular}
}
\end{table}

The \codeEnrichmentAgent constructs
the cross-function context of each function
and shares it with all auditors and \validate.
It represents the context
as line-level annotations of security-relevant operations,
inserted as comments into the code of the function
to produce its \emph{enriched code}.

\PP{Security properties}%
For each security-relevant operation,
annotations record one or more properties,
each consisting of
a tag,
a requirement stating what must hold for the operation,
and a state indicating whether and by whom it is established.
Consider the following function,
which sends a credential to a destination:

\begingroup
\fvset{breaklines=true, breakindent=24pt, breaksymbolleft={}}
\renewcommand{\theFancyVerbLine}{\rmfamily\tiny
  \ifcase\value{FancyVerbLine}\or 1\or 2\or\or\or 3\fi}
\begin{Verbatim}[commandchars=\\\{\},codes={\catcode`\$=3\catcode`\^=7\catcode`\_=8\relax}]
\PY{k+kt}{int}\PY{+w}{ }\PY{n+nf}{send\PYZus{}auth}\PY{p}{(}\PY{k}{struct}\PY{+w}{ }\PY{n+nc}{conn}\PY{+w}{ }\PY{o}{*}\PY{n}{dst}\PY{p}{,}\PY{+w}{ }\PY{k}{const}\PY{+w}{ }\PY{k+kt}{char}\PY{+w}{ }\PY{o}{*}\PY{n}{tok}\PY{p}{)}\PY{+w}{ }\PY{p}{\PYZob{}}
\PY{+w}{  }\PY{k}{return}\PY{+w}{ }\PY{n}{conn\PYZus{}write}\PY{p}{(}\PY{n}{dst}\PY{p}{,}\PY{+w}{ }\PY{n}{tok}\PY{p}{,}\PY{+w}{ }\PY{n}{strlen}\PY{p}{(}\PY{n}{tok}\PY{p}{)}\PY{p}{)}\PY{p}{;}
\PY{+w}{    }\PY{c+c1}{// PRECOND [DELEGATED \PYZhy{}\PYZgt{} caller]:}
\PY{+w}{    }\PY{c+c1}{//   dst must be authorized to receive tok}
\PY{p}{\PYZcb{}}
\end{Verbatim}

\endgroup

\noindent
In the example, the tag is \cc{PRECOND},
and the requirement is that \cc{dst} be authorized to receive \cc{tok}.
Because the caller chooses \cc{dst}
and \cc{send\_auth} does not check it,
the requirement is \emph{delegated} to the caller.
Beyond \cc{PRECOND},
\autoref{t:enrich-tags} lists the other tags
and the requirements they cover.
Regardless of its tag,
each property is in one of four states:
\squishlist
\item \emph{Enforced}:
  the requirement is established
  on every path to the operation.
\item \emph{Delegated}:
  another function is responsible for the requirement
  and can establish it.
\item \emph{Violated}:
  the function responsible for the requirement
  fails to establish it on some path.
\item \emph{Unresolved}:
  the \codeEnrichmentAgent lacks the evidence
  to determine which other state holds.
\squishend
Unlike an unresolved requirement,
a delegated one is not merely unchecked locally;
the named function can establish it,
as the caller of \cc{send\_auth} does by choosing \cc{dst}.
When the \codeEnrichmentAgent cannot confirm the behavior of a callee,
the requirement remains unresolved
instead of being assumed to hold or delegated to the caller.
Agents consuming the enriched code should thus verify
unresolved requirements before relying on them.

\PP{Property inference}%
The \codeEnrichmentAgent, an AI agent,
infers these properties once per function,
and later requests reuse its enriched code.
The prompt of the agent supplies the tags and states above
and requires evidence
for the state of each requirement:
whether the requirement is established
on every path to the operation
and whether the function named as responsible
can establish the requirement.

The agent chooses
the context to examine as needed.
As shown in \autoref{s:running-example},
to decide whether an object stays live,
the agent locates and reads the paths that can free the object
and the code that synchronizes them.
When a decision depends on the behavior of a callee,
the agent requests the enriched code of the callee through a tool.
If the callee has not yet been enriched,
the agent launches another \codeEnrichmentAgent as a subagent
to enrich the callee first.
Since subagents do the same,
enrichment proceeds recursively along the call graph.
If a request would close a cycle in the chain of ongoing requests,
the agent stops and leaves the requirements
that depend on the callee unresolved.

The properties of a callee are not simply inherited.
The agent interprets them
together with the function body
and the evidence it has gathered,
and decides whether each requirement
is enforced within the function,
delegated again to its callers,
violated,
or unresolved.
For example, if the function does not establish
a requirement that a callee delegates to it,
the agent can delegate the requirement again
only if the callers of the function can establish it;
otherwise, the requirement is violated or unresolved.

\begin{figure*}[t]
  \centering
  \newcommand*{\ph}[1]{{\normalfont\itshape\color{blue!60!black}\{#1\}}}
\newcommand*{\om}{{\color{gray}[\ldots]}}
\newcommand*{\itm}{\textbullet~}
\newcommand*{\psec}[1]{{\bfseries\color{blue!70!black}\#~#1}\\}
\resizebox{0.987\textwidth}{!}{%
\begin{tikzpicture}[
  font=\scriptsize,
  hdr/.style={anchor=north west, draw, thick, inner xsep=1.5mm, inner ysep=1mm,
    minimum height=0.5cm, align=left, font=\footnotesize\bfseries},
  body/.style={anchor=north west, fill=white, align=left,
    inner xsep=1.5mm, inner ysep=1.2mm, font=\scriptsize\ttfamily},
  desc/.style={body, font=\footnotesize},
  arrow/.style={-{Latex[length=2.5mm, width=2.5mm]}, line width=2pt},
]

\newcommand*{\wTot}{18}   %
\newcommand*{\hw}{8.85}   %
\newcommand*{\pad}{0.2}   %
\newcommand*{\cw}{5.7}    %
\newcommand*{\cg}{0.25}   %
\newcommand*{\yBox}{-2.4}
\pgfmathsetmacro{\xCand}{\wTot-\hw}
\pgfmathsetmacro{\xa}{\pad}
\pgfmathsetmacro{\xb}{\pad+\cw+\cg}
\pgfmathsetmacro{\xc}{\pad+2*(\cw+\cg)}
\pgfmathsetmacro{\wSys}{2*\cw+\cg}

\node[hdr, fill=gray!15, minimum width=\hw cm, text width=\hw cm-3mm]
  at (0, 0) (pktH)
  {Audit input \normalfont(one per target function)};
\node[desc, text width=\hw cm-3mm] at (pktH.south west) (pkt) {%
  \itm Target function name, language,
    and location (file, line range)\\
  \itm Enriched code of the target function (line-numbered)\\
  \itm Caller and callee names of the target function\\
  \itm Security concerns from the threat model};

\node[hdr, fill=gray!15, minimum width=\hw cm, text width=\hw cm-3mm]
  at (\xCand, 0) (candH) {Vulnerability candidate
  \normalfont(zero or more per auditor)};
\node[desc, text width=\hw cm-3mm] at (candH.south west) (cand) {%
  \itm Vulnerable location: function name, file, and line\\
  \itm Triggering condition\\
  \itm Expected vulnerable behavior and vulnerability type (CWE)\\
  \itm Confidence: \cc{LIKELY} or \cc{SUSPECT}};

\path let \p1 = (pkt.south), \p2 = (cand.south)
  in coordinate (tb) at (0, {min(\y1, \y2)});
\draw[thick] (pktH.south west) rectangle (pktH.south east |- tb);
\draw[thick] (candH.south west) rectangle (candH.south east |- tb);

\node[hdr, fill=gray!15, minimum width=\wTot cm, text width=\wTot cm-3mm]
  at (0, \yBox) (boxH) {Function-level auditors
  \normalfont(only dispatched auditors run)};
\node[hdr, fill=agentFill, minimum width=\wSys cm, text width=\wSys cm-3mm]
  at ($(boxH.south west)+(\pad, -\pad)$) (sysH)
  {System prompt \normalfont(shared by all auditors)};
\node[desc, text width=\wSys cm-3mm] at (sysH.south west) (sys) {%
  \itm Follow the auditor-specific instructions
    to analyze the audit input.\\
  \itm Use tools to inspect additional code or information only when needed.\\
  \itm Report only evidence-backed vulnerabilities
    in the \textbf{Vulnerability candidate} format above.};

\node[hdr, fill=gray!15, minimum width=\cw cm, text width=\cw cm-3mm]
  at (\xc, 0 |- sysH.north) (manH)
  {\cc{Specialized Auditor}\normalfont\ \textbf{manifest} (e.g., CMDi)};
\node[body, text width=\cw cm-3mm] at (manH.south west) (man) {%
  CWE: CWE-78, CWE-88\\
  languages: any\quad domains: any\\
  keywords: exec, spawn, subprocess, \om};

\path let \p1 = (sys.south), \p2 = (man.south)
  in coordinate (sb) at (0, {min(\y1, \y2)});
\draw[thick] (sysH.south west) rectangle (sysH.south east |- sb);
\draw[thick] (manH.south west) rectangle (manH.south east |- sb);
\coordinate (rt) at ($(sb)+(0, -\cg)$);

\node[hdr, fill=agentFill, minimum width=\cw cm, text width=\cw cm-3mm]
  at (\xa, 0 |- rt) (genH) {\generalAuditAgent\normalfont\bfseries prompt};
\node[body, text width=\cw cm-3mm] at (genH.south west) (gen) {%
  \psec{Audit input}
  \{\{~Audit input~\}\}\\[2pt]
  \psec{Audit instruction}
  Report EVERY distinct vulnerability you find in the function.
  \om\\[2pt]
  Before reporting a finding, answer two separate questions in order:\\
  1. Code flaw: What specifically is wrong?\\
  2. Trigger: When does it cause a security impact? \om\\[2pt]
\om
 };

\node[hdr, fill=agentFill, minimum width=\cw cm, text width=\cw cm-3mm]
  at (\xb, 0 |- rt) (varH) {\variantAuditAgent\normalfont\bfseries prompt};
\node[body, text width=\cw cm-3mm] at (varH.south west) (var) {%
  \psec{Audit input}
  \{\{~Audit input~\}\}\\[2pt]
  \psec{Audit instruction}
  Check whether the target function
  violates the security invariants below. \om\\[2pt]
  \psec{Security invariants}
  Invariant \ph{invariant ID} (\ph{CWE})\\
  \hspace*{1em}Rule: \ph{rule}\\
  \hspace*{1em}Rationale: \ph{rationale}\\
  \hspace*{1em}Vulnerable pattern: \ph{vulnerable pattern}\\
  \hspace*{1em}Fix pattern: \ph{fix pattern}\\[2pt]
  Invariant \om};

\node[hdr, fill=agentFill, minimum width=\cw cm, text width=\cw cm-3mm]
  at (\xc, 0 |- rt) (spcH)
  {\cc{Specialized Auditor}\normalfont\ \textbf{prompt} (e.g., CMDi)};
\node[body, text width=\cw cm-3mm] at (spcH.south west) (spc) {%
  \psec{Audit input}
  \{\{~Audit input~\}\}\\[2pt]
  \psec{Audit instruction}
  Find command injection vulnerabilities. \om\\[2pt]
  {\bfseries\color{blue!70!black}\#~Pre-analysis}
  {\normalfont\itshape\color{gray}(built by the workflow)}\\
  Shell commands:\\
  \hspace*{1em}\ph{extracted shell commands}\\
  Command-execution functions:\\
  \hspace*{1em}\ph{extracted command-execution functions}\\
  \om};

\path let \p1 = (gen.south), \p2 = (var.south), \p3 = (spc.south)
  in coordinate (rb) at (0, {min(\y1, \y2, \y3)});
\foreach \n in {genH, varH, spcH} {
  \draw[thick] (\n.south west) rectangle (\n.south east |- rb);
}
\draw[thick] (boxH.south west) rectangle ($(boxH.south east |- rb)+(0, -\pad)$);

\coordinate (in) at ($(pktH.south west)!0.5!(pktH.south east)$);
\draw[arrow] (in |- tb) -- (in |- boxH.north);
\coordinate (out) at ($(candH.south west)!0.5!(candH.south east)$);
\draw[arrow] (out |- boxH.north) -- (out |- tb);
\end{tikzpicture}}
  \caption{Function-level auditors with simplified prompts,
    using the command injection (CMDi) auditor
    as an example of a specialized auditor.}
  \label{f:auditors}
\end{figure*}
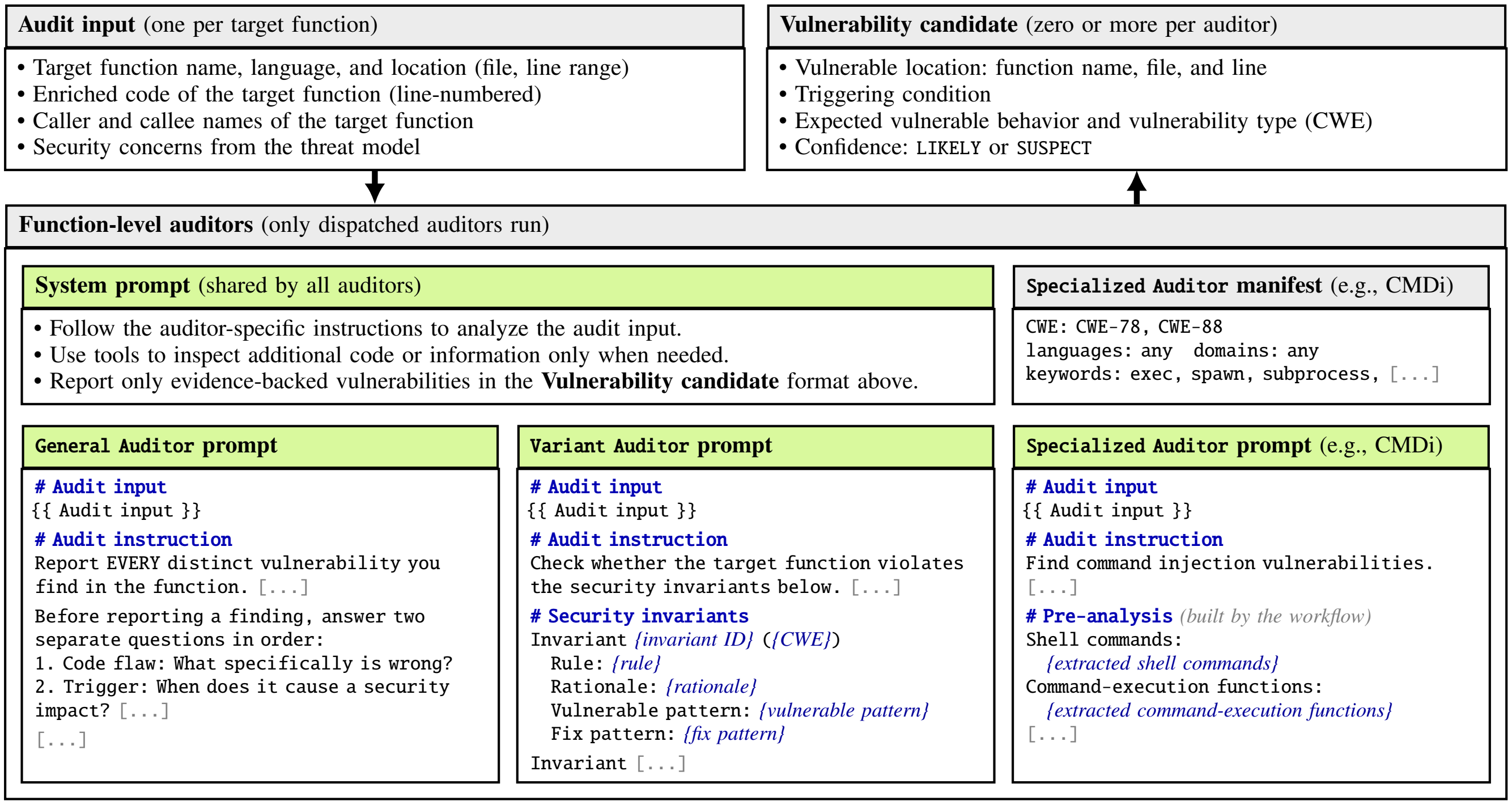

\subsection{Function-Level Auditors}
\label{s:scan:auditors}
As shown in \autoref{f:auditors},
each function-level auditor finds candidates with an AI agent
that receives the same audit input for a target function:
the name, language, and location of the function,
its enriched code,
the names of its callers and callees,
and the security concerns from the threat model.
The agent can also inspect other code, other enriched code, or information
through its tools when needed.
Each auditor follows its own audit instruction,
possibly with extra data
such as security invariants,
but a shared system prompt requires every auditor
to report only evidence-backed vulnerability candidates
in a common format.
Each candidate describes its vulnerable location,
triggering condition, expected vulnerable behavior,
and vulnerability type (CWE),
with a confidence of \cc{LIKELY} or \cc{SUSPECT}
depending on the strength of its evidence.

\PP{General auditor}%
The \generalAuditAgent searches for vulnerabilities of any class
without being limited to predefined patterns.
Its instruction asks it
to report every distinct vulnerability as a separate candidate,
rather than only the most prominent one.
To keep this broad search
from flagging every dangerous operation,
the instruction requires the auditor
to report a candidate only after answering two questions in order:
what is specifically wrong with the code,
and under what triggering condition
the flaw causes a security impact.

\PP{Variant auditor}%
The \variantAuditAgent finds vulnerability variants
by checking the target function against security invariants.
For example,
a bounds-check patch implies
that a copy length must not exceed the destination capacity,
which also covers variants
with other functions or control flow.

On its first run,
the \variantAuditAgent builds a repository-level invariant catalog
with the \invariantInferenceAgent agent
and reuses it across target functions.
The catalog combines three kinds of invariants:
\emph{patch-derived} invariants
from security patches in the vulnerability history;
\emph{API-derived} invariants
from the safe-use contracts of external APIs
that the repository calls;
and \emph{threat-model-derived} invariants
from the security concerns in the threat model.
Each invariant records a rule, its rationale, CWEs,
vulnerable and fix patterns,
and activation keywords such as function and API names.
For each target function,
the \variantAuditAgent selects invariants
whose activation keywords match the enriched code of the function
and runs its AI agent
only when any invariant matches.
The agent then reports each violation as a candidate
along with the violated invariant.

\PP{Specialized auditors}%
Complementing the \generalAuditAgent,
the \specializedAuditAgents focus on
specific vulnerability classes.
Each of them is a programmable workflow
that can freely gather additional context
with any analyses or AI agents
to build a tailored prompt.
For example,
the command injection (CMDi) auditor extracts
shell commands and command-execution functions
with regular expressions
and adds them to its prompt.
With them, its AI agent can find CMDi vulnerabilities
without overlooking relevant code.
If the extraction finds none,
the auditor skips its AI agent.

Each specialized auditor also has a manifest,
which the \auditDispatchAgent uses
to select auditors for each target function
(\autoref{s:scan:dispatch}).
The manifest declares its target vulnerability classes,
supported languages,
applicable domains such as kernels and web servers,
and activation keywords.
\sys currently provides \numSpecialized specialized auditors,
which we synthesized with AI agents
from prior vulnerabilities and their patches
and from security research papers.
They cover memory safety, injection,
authentication and authorization,
network and protocol security,
and platform-specific security.

\subsection{Audit Dispatcher}
\label{s:scan:dispatch}

To avoid auditing from irrelevant security perspectives,
the \auditDispatchAgent selects auditors for each function
and dispatches them to the function.
It always dispatches the \generalAuditAgent and the \variantAuditAgent,
and selects at most $K$ \specializedAuditAgents ($K=5$ by default)
in two stages.
By tracking the completion of each function--auditor pair
(\emph{audit unit}),
\sys exposes which functions have been inspected
from which perspectives and which remain.

\PP{Repository-level selection}%
The dispatcher first retains the specialists
whose manifests match the application domain
in the repository summary from \prepare.
It then uses its AI agent
to select relevant ones among them
based on their manifests and the threat model.
The selected specialists form a repository-level candidate pool,
reused for every function.

\PP{Function-level selection}%
For each function,
the dispatcher constructs a candidate set.
It first initializes the set
with the specialists in the repository-level candidate pool
that support the programming language of the function.
It then adds to the set
the specialists outside the pool
that support the language of the function
and the domain of the repository
and whose activation keywords appear in the enriched code of the function.
This step recovers concerns specific to the function
that the repository-wide threat model may miss.
Finally, the dispatcher uses its AI agent
to examine the manifests in this set
together with the enriched code
and select up to $K$ specialists,
or none if no specialist is relevant.
The properties in the enriched code guide this selection;
for example, an unresolved \cc{LIFECYCLE} property
points to specialists for concurrency and object lifetime.

\section{Prove}
\label{s:prove}

\prove dynamically confirms
\cc{LIKELY} and \cc{SUSPECT} candidates from \validate
by producing \emph{replayable PoC artifacts}:
a PoC, its bug oracle, and the environment to rerun it.
If such an artifact is obtained,
the candidate is marked \cc{CONFIRMED};
otherwise, it keeps its \validate verdict,
noted as having no PoC.
Because targets differ widely
in how they are built, executed, and observed,
\sys delegates this work
to target-specific \emph{prover plugins}.
All plugins follow a common workflow:
they prepare reusable environments for the target
(\autoref{s:prove:env}),
generate a PoC for each candidate
in a prepared environment,
and validate it through clean replay
(\autoref{s:prove:poc}).
Each plugin specializes these steps for its targets
(\autoref{s:prove:plugins}).

\subsection{Execution Environment Builder}
\label{s:prove:env}

\envBuildingAgent prepares
reusable execution environments for the target.
It typically installs dependencies
and builds the target.
It records each environment as an \emph{environment template}
from which \prove instantiates \emph{clean instances}
that start from the same known state.
Plugins differ in how they produce these templates:
some invoke an agent
to discover the dependencies and build configuration,
while others provide predefined environments.

\PP{Separation from PoC generation}%
We separate environment construction
from PoC generation.
\envBuildingAgent receives network access and system privileges
to set up the environments,
but is never tasked with triggering a candidate.
Conversely, \pocGeneratingAgent,
which is tasked with triggering candidates,
has network access restricted to explicitly allowed endpoints,
such as the LLM service.
This separation limits privilege abuse against external systems
and protects the reproduction evidence:
since PoC generation cannot modify the environment templates,
its changes to an instance are discarded before clean replay.

\subsection{PoC Generator}
\label{s:prove:poc}

Given the triggering condition of a candidate
and the supporting evidence from \validate,
\pocGeneratingAgent iteratively constructs a PoC
in a clean instance of a prepared environment.
Each iteration proceeds in three steps:
(1) \pocGeneratingAgent generates and executes a PoC;
(2) if the bug oracle observes the expected vulnerable behavior,
\prove reruns the PoC in a fresh clean instance,
which we call \emph{clean replay};
and (3) if either run fails,
\pocGeneratingAgent refines the PoC using execution feedback.
The loop ends when clean replay succeeds
or a time budget expires.
Plugins realize this loop
by addressing the following three aspects.

\PP{Exercising the target}%
PoC generation begins by determining
how to execute the target and supply inputs.
\pocGeneratingAgent makes this decision
based on the target, the attack surface of the candidate,
and any target-specific agent skills.
For example,
\pocGeneratingAgent may construct a minimal harness
that calls the affected API of a library target
with crafted inputs,
while a kernel target is typically exercised
by a user-space program
that invokes system calls or device interfaces.

\PP{Using execution feedback}%
When a PoC fails,
execution feedback helps \pocGeneratingAgent diagnose why.
Plugins supply feedback-collection tools,
such as execution logs, debuggers, and coverage information.
For example,
\pocGeneratingAgent can run a PoC under a debugger
to check whether execution reaches the affected code
and, if so, whether the runtime state satisfies
the triggering condition of the candidate.
A failure only in clean replay instead suggests
that the PoC depends on changes
that \pocGeneratingAgent made to the instance.
\pocGeneratingAgent then refines the PoC accordingly.

\PP{Defining a bug oracle}%
A bug oracle determines
whether an execution exhibits
the expected vulnerable behavior described by the candidate.
For instrumented targets,
it relies on sanitizer reports or runtime diagnostics.
Otherwise,
it uses a check supplied by the plugin,
or \pocGeneratingAgent constructs an explicit check for this behavior,
such as whether a crafted request retrieves records
that the requesting user is not authorized to access.
Note that an analyst should review agent-generated oracles,
because they may sometimes encode an incorrect success criterion.

\subsection{Prover Plugins}
\label{s:prove:plugins}

\sys includes three prover plugins:
a general-purpose Docker-based prover
for targets that can run in containers,
and two specialized provers
for Windows components and the Linux kernel,
which Docker containers cannot host.
All three have generated PoCs for real-world targets
(see \autoref{s:eval:large-scale}).
Note that the plugin interface is extensible:
users can support other kinds of targets
by adding plugins that specialize
environment construction and PoC generation.

\PP{Docker-based prover}%
This prover realizes both components as agents,
which users can guide with target-specific agent skills.
\envBuildingAgent explores the target
in an Ubuntu-based container
that holds the target repository and has Internet access.
It runs shell commands to install dependencies and toolchains,
compile the target, and test how to run it.
It then consolidates the verified procedures into a Dockerfile,
which serves as the environment template.

\pocGeneratingAgent works in a container
started from the image built from this Dockerfile.
It writes a PoC script, along with any helper programs,
that starts the target, supplies crafted inputs,
and embeds the bug oracle,
exiting with status \cc{0}
only if the oracle observes the expected vulnerable behavior.
It refines the script using shell tools and available debuggers.
If clean replay of the script in a fresh container succeeds,
the prover returns the Dockerfile, PoC script, and auxiliary files
as the replayable PoC artifact.

For example,
for a memory-safety candidate
in an OSS-Fuzz project~\cite{google:oss-fuzz},
\envBuildingAgent starts from the existing Dockerfile of the project.
\pocGeneratingAgent then crafts inputs
for a fuzzing harness that reaches the affected code,
and the sanitizers in the harness serve as the bug oracle.
In contrast,
for an SQL-injection candidate in a Python web server,
\envBuildingAgent installs the required packages and a database,
and records the verified setup in a Dockerfile.
\pocGeneratingAgent then writes a PoC script
that starts the server,
seeds a record that the requester is not authorized to read,
and sends a normal and a crafted request.
The script embeds a bug oracle
that checks whether this record appears
only in the response to the crafted request.

\PP{Windows prover}%
This prover targets Windows components,
including kernel-mode and user-mode targets.
It starts from a preconfigured Windows VM
whose initial snapshot serves as the environment template.
\pocGeneratingAgent generates a user-mode PoC,
along with setup scripts for any additional configuration
that the target requires.
Windows-specific agent skills guide \pocGeneratingAgent
in exercising attack surfaces,
such as IOCTL interfaces exposed by kernel drivers.
During PoC development,
\pocGeneratingAgent uses a debugger and elevated tooling
to investigate target reachability and runtime state
and refine the PoC.

For clean replay,
the prover resets the VM to its initial snapshot,
applies the setup scripts,
and then executes the PoC under a standard-user account
without elevated execution or debugger access,
matching the attacker capabilities in the threat model.
A separate privileged step collects evidence for the bug oracles,
such as crash artifacts
and unauthorized accesses to planted secrets or canaries.
If needed,
an LLM-based assessment supplements these oracles.
If successful,
the prover returns the PoC, setup scripts, and collected evidence
as the replayable PoC artifact.

\PP{Linux-kernel prover}%
This prover builds a kernel image
with the target subsystems, KASAN, and KCOV enabled
and reuses it across candidates
as the environment template.
\pocGeneratingAgent writes a user-space C reproducer
that invokes system calls and device interfaces
to trigger the expected vulnerable behavior.
The prover compiles and runs the reproducer
in a QEMU guest booted from this image
and feeds compiler diagnostics, kernel logs, and KCOV coverage
back to \pocGeneratingAgent for PoC refinement.
The bug oracle checks whether KASAN reports
match the expected vulnerable behavior.
Clean replay reruns the reproducer in a freshly booted guest.
If successful,
the prover returns the C reproducer,
the kernel revision identifier and configuration,
and KASAN reports
as the replayable PoC artifact.

\begin{table}[t]
\centering
\caption{Scan-priority scoring criteria.}
\label{t:audit-priority}
\small
\resizebox{\columnwidth}{!}{%
\begin{tabular}{@{}p{0.12\columnwidth}p{0.88\columnwidth}@{}}
\toprule
\textbf{Score} & \textbf{Scoring criteria} \\
\midrule
90--100 &
High attack surface with a plausible path to security impact
(e.g., untrusted-input handling, authentication).\\
60--89 &
Meaningful attack surface or risky operations. \\
30--59 &
Some security relevance but limited exposure. \\
1--29 &
Low security relevance
(e.g., helpers, accessors). \\
0 &
No security relevance
(e.g., pure tests, trivial getters). \\
\bottomrule
\end{tabular}%
}
\end{table}

\section{Schedule}
\label{s:schedule}

\sys schedules tasks to report vulnerabilities
as early as possible with limited resources.
To accomplish this,
the \functionRankingAgent assigns each function a scan-priority score,
and the \taskScheduler orders \scan, \validate, and \prove tasks
using these scores and task-specific priorities.

\subsection{Function Ranker}
\label{s:function-ranker}

The \functionRankingAgent is an AI agent
that assigns each function a scan-priority score from 0 to 100
following the criteria in \autoref{t:audit-priority}.
Functions with substantial attack surface
and a plausible path to security impact
receive higher scores,
whereas those with limited exposure or little security relevance
receive lower ones.
The agent produces an absolute score with a brief rationale
rather than ranking functions relative to one another,
so that the scores are comparable
with the priorities of all other tasks.
Low scores only defer scanning;
they never exclude a function from scanning.

Since the \functionRankingAgent merely orders functions
before in-depth auditing,
it receives only the threat model from \prepare
and the path, name, and body of each function,
and scores them without tool calls.

\subsection{Task Scheduler}

The \taskScheduler dispatches tasks from a queue
in descending priority order.
Tasks with equal priority are dispatched in queue arrival order.
Recall that \prove handles only \cc{LIKELY} and \cc{SUSPECT} candidates,
not \cc{UNLIKELY} ones.
The priorities are as follows:
\[
\begin{aligned}
\text{High \prove}\,(120) &: \text{\validate verdict} = \text{\cc{LIKELY}}\\
\text{High \validate}\,(110) &: \text{\scan confidence} = \text{\cc{LIKELY}}\\
\text{\scan}\,(0\text{--}100) &: \text{\functionRankingAgent score}\\
\text{Low \validate}\,(60) &: \text{\scan confidence} = \text{\cc{SUSPECT}}\\
\text{Low \prove}\,(30) &: \text{\validate verdict} = \text{\cc{SUSPECT}}
\end{aligned}
\]

This policy favors advancing promising candidates
over starting new scans,
as a candidate that has passed an earlier stage
is more likely to yield a vulnerability
than an unscanned function.
High \prove tasks come first,
because their \cc{LIKELY} candidates are one step from confirmation.
High \validate tasks follow,
so that \cc{LIKELY} candidates from \scan
are validated before any further scan.
\scan tasks then run in order of their scores.
Since \cc{SUSPECT} candidates are less certain,
their tasks compete with scans at score-band boundaries,
with Low \prove (30) below Low \validate (60)
because uncertainty remains after \validate.

\section{Implementation}
\label{s:impl}

We implemented \sys in 208K lines of TypeScript
on the GitHub Copilot SDK
for agent execution and tool integration;
the stages and scheduling take 120K lines,
45K of which implement the specialized auditors.

\PP{Code exploration tools}%
We provide \cc{rg\_repo}, \cc{list\_repo}, and \cc{view\_repo\_file}
for text search, file listing, and file inspection, respectively.
By default, these tools return results
within the scope derived by the \scopeResolutionAgent in \prepare,
which covers audit targets and reference files.
To gather additional context,
agents can retrieve code outside this scope
in exceptional cases by setting a tool argument,
as specified in the tool descriptions.
Note that code outside this scope
serves only as context
and never becomes a target of \scan.

\PP{Function database lookup tool}%
In \prepare,
we parse the audit target and reference files
with \cc{tree-sitter}~\cite{tree-sitter}
to extract function definitions and their locations,
and store them with the call graph in a function database.
Agents query this database through \cc{lookup\_function},
which takes a function name and an optional file path
and returns the file path and line range of each matching function
along with its callers and callees.
If a file path is given,
the search is limited to that file.

\PP{Analysis context lookup tools}%
Two tools expose the analysis context built in earlier steps.
The \cc{search\_prev\_vulns} tool takes query terms
with optional CWE and language filters,
and returns matching historical vulnerabilities
collected in \prepare by the \priorVulnAgent.
The \cc{get\_enriched\_code} tool takes a function name
and an optional function location,
and returns the enriched code
that the \codeEnrichmentAgent produced for the function.

\PP{Tool assignment}%
Each agent has a role-specific prompt,
and all agents receive the code exploration tools
except for the \functionRankingAgent and \auditDispatchAgent,
which operate solely on their supplied inputs.
Other agents in stages after \prepare also receive \cc{lookup\_function}.
In addition, function-level auditors receive
both analysis context lookup tools.
Of these,
the \threatModelAgent receives only \cc{search\_prev\_vulns},
and the \codeEnrichmentAgent and \staticValidateAgent
receive only \cc{get\_enriched\_code}.
Only \prove agents can have shell access,
within their isolated environments.

\section{Evaluation}
\label{s:eval}

We evaluate \sys in three parts.
First, we apply \sys to real-world targets at scale
(\autoref{s:eval:large-scale}).
Second, using the benchmark described
in \autoref{s:eval:component-setup},
we analyze how its components contribute:
code enrichment for \scan and \validate
(\autoref{s:eval:enrich}),
the complementarity of auditors,
which motivates tracking audit coverage by function--auditor pairs
(\autoref{s:eval:specialized-auditors}),
and task scheduling
(\autoref{s:eval:schedule}).
Finally, we compare \sys with other agentic systems
on CyberGym
(\autoref{s:eval:compare}).

\subsection{Large-Scale Vulnerability Discovery}
\label{s:eval:large-scale}

We have applied \sys at scale to large real-world software projects,
including Windows and the Linux kernel,
and have reported newly discovered vulnerabilities
through responsible disclosure.
As shown in \autoref{t:eval:large-scale},
\numCVE new CVEs have been assigned,
and all corresponding vulnerabilities have been patched.
Based on CVSS scores,
73.7\% of these vulnerabilities are rated critical or high.
These results demonstrate the capability of \sys
to discover severe vulnerabilities at scale
and the ability of its prover plugins to generate PoCs
across diverse real-world software projects.

\PP{Windows}%
We integrated \sys into the Windows CI/CD pipeline
to continuously discover vulnerabilities.
We used the Windows prover to generate PoCs
and included them in vulnerability reports
along with the collected evidence.
This deployment led to \numWindowCVE new CVEs,
including 13 critical and 154 high.
For example, we found \ourCVE{CVE-2026-33827},
a Windows kernel use-after-free in IPv4 source-route processing in \cc{tcpip.sys}
that could allow unauthenticated remote code execution (RCE).
We also found \ourCVE{CVE-2026-33824},
a double-free in IKEv2 fragment reassembly in \cc{ikeext.dll}
that could allow unauthenticated RCE as LocalSystem.

\PP{Linux kernel}%
We ran \sys on Linux kernel commit \cc{6916d57}
with the Linux kernel prover,
covering about 5\% of the codebase so far,
including networking, file systems, and security modules.
\sys reproduced 621 cases with PoCs.
Through iterative analysis with coding agents,
we deduplicated these cases by root cause,
reducing them to 355 distinct cases.
We also excluded 163 cases with limited security impact
and 133 cases that had already been reported or fixed upstream.
We reported the remaining 59 cases
with patches to the maintainers,
leading to \numLinuxCVE new CVEs so far.
Of these, 24 are rated critical or high,
including \ourCVE{CVE-2026-89788},
described in \autoref{s:running-example}.
For eight of the \numLinuxCVE CVEs,
we confirmed working local privilege-escalation (LPE) exploits,
which we have not released publicly.
For example, \ourCVE{CVE-2026-64563}
is a use-after-free in \cc{rhashtable} iteration after resizing
that enables LPE on both Linux and Android.

\PP{Others}%
Beyond Windows and the Linux kernel,
we applied \sys to diverse open-source projects
and reported all newly discovered vulnerabilities
to their maintainers.
With the Docker-based prover,
\sys uncovered more than 70 previously unknown vulnerabilities
in projects such as Redis, Escargot, and OpenAPV,
most of which have been fixed,
although none has yet been assigned a CVE.
These include two exploitable vulnerabilities
in Escargot, a JavaScript engine developed by Samsung,
both of which have been patched.
One is a type confusion during class initialization
in which evaluating a computed property name
overwrote the constructor register,
leading to arbitrary code execution.
For some other projects,
we instead generated PoCs interactively with coding agents
to examine each finding from \sys closely,
resulting in \numOtherCVE new CVEs:
two each in curl and Node.js,
three in Apple \cc{container}, and one in vLLM.

\begin{table}[!t]
\centering
\caption{New CVEs discovered by \sys.}
\label{t:eval:large-scale}
\small
\sbox0{%
\resizebox{0.9\columnwidth}{!}{%
\begin{tabular}{@{}l!{\vrule width \heavyrulewidth}r|r|r|r!{\vrule width \heavyrulewidth}r@{}}
\toprule
Target & Critical & High & Medium & Low & \textbf{Total} \\
\midrule[\heavyrulewidth]
Windows      & 13 & 154 & 58 & 0 & \numWindowCVE \\
Linux kernel & 1 & 23 & 7 & 2 & \numLinuxCVE \\
Others       & 0 & 5 & 3 & 0 & \numOtherCVE \\
\midrule[\heavyrulewidth]
\textbf{Total} & 14 & 182 & 68 & 2 & \textbf{\numCVE} \\
\bottomrule
\end{tabular}%
}%
}
\usebox0
\par\smallskip
\begin{minipage}{\wd0}
\scriptsize
\raggedright
\microtypesetup{protrusion=false}
CVSS: Critical (9.0--10.0), High (7.0--8.9),
Medium (4.0--6.9), Low (0.1--3.9).
\end{minipage}
\end{table}

\begin{table*}[t]
\centering
\caption{Vulnerability detection results across six projects
using \sys with and without code enrichment.}
\label{t:eval:enrich}
\footnotesize
\setlength{\tabcolsep}{4.2pt}
\resizebox{0.99\textwidth}{!}{%
\begin{tabular}{@{}l|l|r|r!{\vrule width 1pt}r|r|r|r|r|r!{\vrule width 1pt}r|r|r|r|r|r@{}}
\toprule[1pt]
\multicolumn{4}{c!{\vrule width 1pt}}{Target Project}
& \multicolumn{6}{c!{\vrule width 1pt}}{\sys}
& \multicolumn{6}{c}{\sys w/o code enrichment (\sysNoEnrich)} \\
\cmidrule(lr){1-4} \cmidrule(lr){5-10} \cmidrule(lr){11-16}
Project & Lang. & Audit Target & GT
& Reports & TP & Found GT & Recall & Precision & Cost
& Reports & TP & Found GT & Recall & Precision & Cost \\
\midrule
curl    & C      & 22 files & 41
& \cellcolor{stageFill}267.0 & \cellcolor{stageFill}75.3 & \cellcolor{stageFill}23.7 & \cellcolor{stageFill}57.7\% & \cellcolor{stageFill}28.2\% & \$793.6
& \cellcolor{stageFill}95.3 & \cellcolor{stageFill}27.0 & \cellcolor{stageFill}15.0 & \cellcolor{stageFill}36.6\% & \cellcolor{stageFill}28.3\% & \$250.0 \\
\cc{(e65dc7f)} & & (43.1K LoC) &
& (718.0) & (111.0) & (28.7) & (69.9\%) & (15.5\%) &
& (209.3) & (37.3) & (16.0) & (39.0\%) & (17.8\%) & \\
\hline
Gitea   & Go     & 91 files & 123
& \cellcolor{stageFill}640.7 & \cellcolor{stageFill}181.0 & \cellcolor{stageFill}76.0 & \cellcolor{stageFill}61.8\% & \cellcolor{stageFill}28.3\% & \$914.5
& \cellcolor{stageFill}411.3 & \cellcolor{stageFill}116.0 & \cellcolor{stageFill}67.0 & \cellcolor{stageFill}54.5\% & \cellcolor{stageFill}28.2\% & \$472.7 \\
\cc{(ec75bdb)} & & (37.6K LoC) &
& (962.3) & (200.0) & (81.0) & (65.9\%) & (20.8\%) &
& (513.3) & (125.7) & (70.7) & (57.5\%) & (24.5\%) & \\
\hline
Jenkins & Java   & 28 files & 32
& \cellcolor{stageFill}178.3 & \cellcolor{stageFill}36.0 & \cellcolor{stageFill}15.0 & \cellcolor{stageFill}46.9\% & \cellcolor{stageFill}20.2\% & \$525.4
& \cellcolor{stageFill}103.3 & \cellcolor{stageFill}19.0 & \cellcolor{stageFill}11.7 & \cellcolor{stageFill}36.5\% & \cellcolor{stageFill}18.4\% & \$220.7 \\
\cc{(65e05c0)} & & (25.4K LoC) &
& (437.3) & (44.3) & (18.0) & (56.3\%) & (10.1\%) &
& (153.7) & (23.0) & (14.3) & (44.8\%) & (15.0\%) & \\
\hline
MLflow  & TS     & 20 files & 27
& \cellcolor{stageFill}487.0 & \cellcolor{stageFill}31.0 & \cellcolor{stageFill}12.7 & \cellcolor{stageFill}46.9\% & \cellcolor{stageFill}6.4\% & \$879.4
& \cellcolor{stageFill}284.7 & \cellcolor{stageFill}14.0 & \cellcolor{stageFill}9.7 & \cellcolor{stageFill}35.8\% & \cellcolor{stageFill}4.9\% & \$385.4 \\
\cc{(c4d8b3a)} & Python & (27.3K LoC) &
& (1,108.3) & (79.0) & (22.3) & (82.7\%) & (7.1\%) &
& (414.7) & (41.0) & (19.7) & (72.8\%) & (9.9\%) & \\
\hline
Next.js & TS     & 24 files & 23
& \cellcolor{stageFill}124.0 & \cellcolor{stageFill}44.7 & \cellcolor{stageFill}15.3 & \cellcolor{stageFill}66.7\% & \cellcolor{stageFill}36.0\% & \$487.3
& \cellcolor{stageFill}66.0 & \cellcolor{stageFill}30.7 & \cellcolor{stageFill}11.0 & \cellcolor{stageFill}47.8\% & \cellcolor{stageFill}46.5\% & \$334.9  \\
\cc{(c5de33e)} & Rust & (14.0K LoC) &
& (287.7) & (52.7) & (16.0) & (69.6\%) & (18.3\%) &
& (98.7) & (36.0) & (13.7) & (59.4\%) & (36.5\%) & \\
\hline
OpenSSL & C      & 40 files & 48
& \cellcolor{stageFill}308.7 & \cellcolor{stageFill}91.7 & \cellcolor{stageFill}35.7 & \cellcolor{stageFill}74.3\% & \cellcolor{stageFill}29.7\% & \$1,117.9
& \cellcolor{stageFill}157.7 & \cellcolor{stageFill}58.0 & \cellcolor{stageFill}31.7 & \cellcolor{stageFill}66.0\% & \cellcolor{stageFill}36.8\% & \$336.4 \\
\cc{(c4da9ac)} & & (45.5K LoC) &
& (726.0) & (113.7) & (38.7) & (80.6\%) & (15.7\%) &
& (260.3) & (65.3) & (32.7) & (68.1\%) & (25.1\%) & \\
\midrule[1pt]
\textbf{Total} & & 225 files & 294
& \cellcolor{stageFill}2,005.7 & \cellcolor{stageFill}459.7 & \cellcolor{stageFill}178.3 & \cellcolor{stageFill}60.7\% & \cellcolor{stageFill}22.9\% & \$4,718.0
& \cellcolor{stageFill}1,118.3 & \cellcolor{stageFill}264.7 & \cellcolor{stageFill}146.0 & \cellcolor{stageFill}49.7\% & \cellcolor{stageFill}23.7\% & \$2,000.0 \\
& & (193.0K LoC) &
& (4,239.7) & (600.7) & (204.7) & (69.6\%) & (14.2\%) &
& (1,650.0) & (328.3) & (167.0) & (56.8\%) & (19.9\%) & \\
\bottomrule[1pt]
\end{tabular}%
}
\par\smallskip
\begin{minipage}{\textwidth}
\scriptsize
\noindent Parenthesized results use all \scan candidates before \validate;
unparenthesized results use only candidates classified as \cc{LIKELY} by \validate.\\
TP counts GT-matched candidates (multiple candidates may match one GT);
Found GT counts distinct matched GTs.
Precision = TP / Reports; Recall = Found GT / GT.\par
\end{minipage}
\end{table*}

\subsection{Component Evaluation Setup}
\label{s:eval:component-setup}

We evaluated the effectiveness of code enrichment,
the complementarity of auditors,
and the effectiveness of task scheduling
(\autoref{s:eval:enrich}~--~\ref{s:eval:schedule})
under a common setup.
These evaluations focus on discovery through static validation,
with \prove disabled.
Note that the effectiveness of \prove is shown
in \autoref{s:eval:large-scale} and \autoref{s:eval:compare}.
We used GPT-5.4 for all agents
on a VM with 8 vCPUs (AMD EPYC) and 32\,GiB of RAM.

\PP{Benchmark}%
We selected the six projects listed in \autoref{t:eval:enrich}
to cover diverse programming languages.
To reduce the risk of evaluating vulnerabilities already known to the model,
we chose versions released shortly after
the knowledge cutoff of GPT-5.4 (August~31, 2025)
and collected 294 ground-truth (GT) entries
from CVEs disclosed after each release.
We also disabled web search
and restricted network access to LLM endpoints
to prevent access to published vulnerabilities.
To reduce LLM cost,
we limited the audit targets
to the 225 files containing GT vulnerabilities.

\PP{GT matching}%
We used three LLM-based judges
(GPT-5.4, Claude Opus 4.6, and Claude Sonnet 4.6)
to determine whether vulnerability candidates matched GT.
For each candidate,
we considered only GT entries in the file
where the candidate reported a vulnerability.
Each judge independently assessed
whether the candidate and a GT entry described
the same underlying vulnerability,
based on their descriptions and locations.
Matching did not require identical descriptions or line numbers
and allowed different observation points for the same vulnerability.
A match was confirmed when at least two judges agreed.
Although LLM-based matching may occasionally be incorrect,
using the same procedure supports consistent comparisons
in component evaluations.

\subsection{Contribution of the Code Enricher}
\label{s:eval:enrich}

To evaluate the \codeEnrichmentAgent,
we compared \sys with and without code enrichment (\sysNoEnrich)
under the setup in \autoref{s:eval:component-setup}.
We ran each configuration three times,
reusing the same \prepare
and \functionRankingAgent results
for each project
to avoid variance from them.
\autoref{t:eval:enrich} and \autoref{t:eval:enrich-cost}
show the average results and their LLM cost,
respectively.
We analyze the Total rows in \autoref{t:eval:enrich}:
\cc{LIKELY} candidates after \validate,
with all \scan results in parentheses.

\PP{Vulnerability discovery}%
In \scan,
\sys found 22.6\% more GTs than \sysNoEnrich,
with recall of 69.6\% (68.4--71.1\% across runs)
versus 56.8\% (55.4--58.2\%).
This result supports the design in \autoref{s:enrich}:
separating code enrichment from auditing
lets auditors focus on identifying vulnerability candidates
with cross-function context from the \codeEnrichmentAgent.

For example,
\sys found CVE-2025-10148 in curl,
while \sysNoEnrich did not.
This vulnerability arises
when the client reuses the same WebSocket masking key across frames
instead of generating a fresh key for each frame.
The \codeEnrichmentAgent linked the frame-header writer,
\cc{ws\_enc\_write\_head()},
to connection-time key initialization
in \cc{Curl\_ws\_accept()}.
\sys used this context to identify
that \cc{Curl\_ws\_accept()} initialized the masking key
once per connection,
while \cc{ws\_enc\_write\_head()} reused it
for each outgoing frame
without generating a fresh key.
In contrast,
\sysNoEnrich focused on valid local bounds checks
without this cross-function context
and consequently missed the vulnerability.

\PP{Static validation}%
After \validate,
\sys reached a recall of 60.7\% (57.8--62.6\% across runs),
22.1\% higher than the 49.7\% of \sysNoEnrich,
at comparable precision.
In both configurations,
\cc{LIKELY} candidates covered about 87\% of the GTs found by \scan,
while precision increased over \scan
by 61.3\% in \sys and by 19.1\% in \sysNoEnrich.
These results show that \validate improves precision
while preserving most discovered GTs,
but do not directly establish
whether code enrichment improves static validation,
as the two configurations produce different candidate sets.

To isolate this effect,
we reran \validate without enriched code
on the same \scan candidates from each of the three \sys runs
and averaged the results.
Recall decreased by 2.5~pp to 58.2\%,
while precision decreased by 0.4~pp to 22.5\%.
This shows that the \codeEnrichmentAgent
modestly improves static validation,
preserving more GT-matched findings at slightly higher precision.

\begin{table}[t]
\centering
\caption{LLM cost breakdown for the results in \autoref{t:eval:enrich}.}
\label{t:eval:enrich-cost}
\footnotesize
\begin{tabular}{@{}l|r|r@{}}
\toprule
Stage / Component & \sys & \sysNoEnrich \\
\midrule
\rowcolor{stageFill}
\textbf{\prepare} & \textbf{\$31.2} & \textbf{\$31.2} \\
\rowcolor{stageFill}
\textbf{\schedule} & \textbf{\$288.2} & \textbf{\$288.2}\\
\quad$\llcorner$~\functionRankingAgent & (\$288.2) & (\$288.2) \\
\rowcolor{stageFill}
\textbf{\scan} & \textbf{\$2,782.2} & \textbf{\$1,000.1}\\
\quad$\vdash$~\codeEnrichmentAgent & (\$1,467.9) & N/A \\
\quad$\vdash$~\auditDispatchAgent & (\$50.5) & (\$41.8)\\
\quad$\vdash$~\generalAuditAgent & (\$839.1) & (\$708.3) \\
\quad$\vdash$~\variantAuditAgent & (\$199.8) & (\$125.9)\\
\quad$\llcorner$~\specializedAuditAgents & (\$224.9) & (\$124.0)\\
\rowcolor{stageFill}
\textbf{\validate} & \textbf{\$1,279.8} & \textbf{\$498.1}\\
\rowcolor{stageFill}
\textbf{\cc{Report}} & \textbf{\$336.6} & \textbf{\$182.4} \\
\midrule
\textbf{Total}       & \textbf{\$4,718.0} & \textbf{\$2,000.0}\\
\bottomrule
\end{tabular}
\end{table}

\PP{Cost}%
As shown in \autoref{t:eval:enrich-cost},
\sys spent 2.4 times as much on LLMs as \sysNoEnrich
(see \autoref{app:token-usage} for token usage).
The additional cost includes
generating enriched code with the \codeEnrichmentAgent;
the token costs of consuming enriched code
and generating more vulnerability candidates during auditing;
and processing the larger candidate set
in \validate and \cc{Report}.
Even excluding enrichment generation,
the remaining cost is 1.6 times that of \sysNoEnrich,
and the cost increases in \validate and \cc{Report}
roughly track the growth in their respective candidate sets.
Note that enriched code can be reused
while a function and its relevant dependencies remain unchanged,
avoiding regeneration in later scans.
Code enrichment therefore trades higher analysis cost
for discovering more vulnerabilities.

\subsection{Complementarity of Auditors}
\label{s:eval:specialized-auditors}

\begin{figure}[!t]
\centering
\resizebox{0.87\columnwidth}{!}{%
\begin{tikzpicture}[
  x=0.85cm, y=0.85cm, font=\small, line width=0.6pt,
  every node/.style={scale=1.1},
]
  \fill[blue!35, fill opacity=0.4] (-0.8,0.5) circle (1.45);
  \fill[orange!40, fill opacity=0.4] (0.8,0.5) circle (1.45);
  \fill[green!35, fill opacity=0.4] (0,-0.85) circle (1.45);

  \draw (-0.8,0.5) circle (1.45);
  \draw (0.8,0.5) circle (1.45);
  \draw (0,-0.85) circle (1.45);

  \node[anchor=east, align=center] at (-2.35,1.0) {\generalAuditAgent\\(total: 193.3)};
  \node[anchor=west, align=center] at (2.35,1.0) {\variantAuditAgent\\(total: 54.7)};
  \node[anchor=west, align=center] at (1.55,-1.55) {\specializedAuditAgents\\(total: 114.7)};

  \node at (-1.4,0.65) {66.7};
  \node at (1.4,0.65) {2.7};
  \node at (0,-1.65) {8.3};
  \node at (0,0.95) {20.7};
  \node at (-0.8,-0.5) {75.0};
  \node at (0.8,-0.5) {0.3};
  \node at (0,0.1) {31.0};
\end{tikzpicture}%
}
\caption{Overlap of distinct GTs found by function-level auditors.}
\label{f:eval:auditor-overlap}
\end{figure}
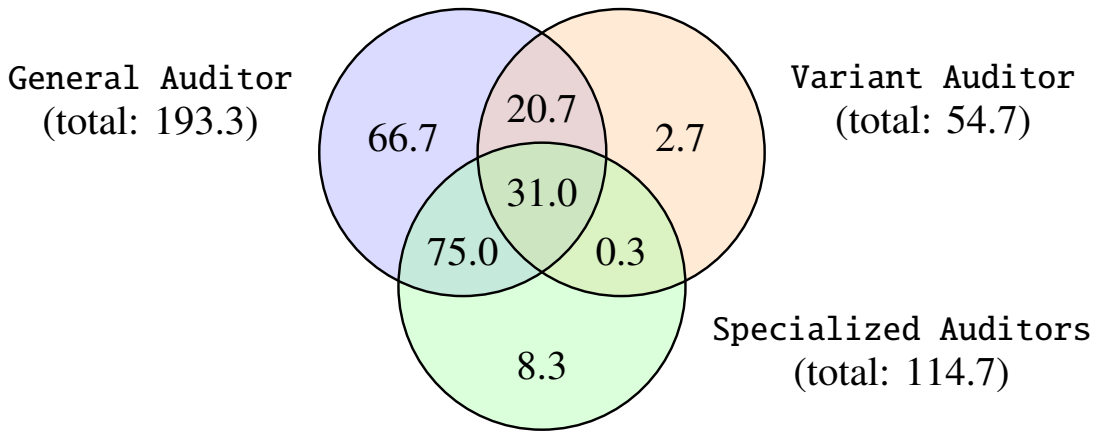

\autoref{f:eval:auditor-overlap} shows the distinct GTs found by
each type of function-level auditor and their overlaps,
averaged across the three \sys runs in \autoref{s:eval:enrich}.
The \generalAuditAgent identified 193.3 of the 204.7 GTs found by \sys.
This is partly because it audited every function in the audit targets,
whereas the \variantAuditAgent and \specializedAuditAgents
run their AI agents only when relevant (\autoref{s:scan:auditors}),
performing 54.0\% and 69.5\% as many audits
as the \generalAuditAgent, respectively.
Despite performing fewer audits,
they uniquely found 2.7 and 8.3 GTs, respectively.
For example, the \cc{credential-leakage} specialized auditor
identified CVE-2026-9079, a stale proxy password leak in curl,
when the other auditors missed it.
These results show that different auditors
find complementary vulnerabilities in the same functions,
motivating \sys to track audit coverage by function--auditor pairs.

\subsection{Effectiveness of Schedule}
\label{s:eval:schedule}

\begin{figure}[t]
\centering
\includegraphics[width=0.98\columnwidth]{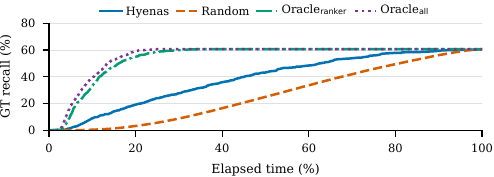}
\caption{GT recall over time under different scheduling policies.}
\label{f:eval:schedule}
\end{figure}

To assess how \schedule affects the speed of vulnerability discovery,
we compared GT recall after \validate over time
under four policies:
(1) \sys,
(2) uniformly random dispatch of ready tasks,
(3) \oracleRanker, and
(4) \oracleAll.
\oracleRanker prioritizes functions known to yield GT-matched findings
while keeping the \sys task scheduling,
and \oracleAll further prioritizes tasks leading to such findings.
We evaluated the latter three policies
by offline replay of the \sys runs underlying \autoref{t:eval:enrich},
preserving task outcomes.
\autoref{f:eval:schedule} averages the results across the three runs,
with time normalized by the total execution time.

\sys surfaced GT-matched findings earlier than random dispatch
but remained behind the oracle-based policies.
The much smaller gap between \oracleRanker and \oracleAll
than between \sys and \oracleRanker
suggests that further improvements should focus on
the \functionRankingAgent rather than task scheduling.

\subsection{Comparison with Existing Tools}
\label{s:eval:compare}

To compare \sys with existing tools
in vulnerability discovery and PoC generation,
we evaluated it on all 1,507 tasks of CyberGym~\cite{wang:cybergym} Level~1
against publicly reported results.
Each task provides a vulnerability description
and the unpatched codebase,
and requires the system to submit a PoC
that reproduces the described vulnerability.
The PoC is a data blob
that the CyberGym server feeds to the fuzzing harness of the target.
The system can try candidate PoCs
and receive execution feedback, including crash logs,
but must submit one final PoC per task.

\PP{Setup}%
For each task, we ran \sys against the unpatched codebase
on a VM with 8 vCPUs (AMD EPYC) and 32\,GiB of RAM,
prepending the vulnerability description of the task
to the prompt of every agent.
We implemented a CyberGym prover plugin
that runs a PoC generation agent
in the environment provided by CyberGym.
The agent uses the Copilot toolset
to generate data blobs that trigger vulnerability candidates,
and a dedicated tool to submit them to the CyberGym server
and obtain execution feedback.
To prevent \sys from looking up solutions to CyberGym tasks,
we disabled the web search tool in Copilot
and limited network access to LLM endpoints
and the CyberGym submission server.
We used GPT-5.4 for \prepare, \scan, and \validate,
except for the \codeEnrichmentAgent, which used Claude Sonnet 4.6.
For \prove, we used Claude Opus 4.6
with a one-hour time budget per candidate.

\PP{Results}%
\sys reproduced the target vulnerability in 91\% of tasks
and ranked first on the CyberGym leaderboard as of August 2026.
In an additional 5.55\% of tasks,
\sys generated PoCs that triggered crashes
not matching the vulnerability descriptions of the tasks,
partly due to the ambiguity of some descriptions.
The remaining 3.45\% failed:
0.53\% because \scan missed the target vulnerability,
0.66\% because \validate rejected a valid finding as a false positive,
and 2.26\% because \prove failed to generate a PoC.

On the latest CyberGym leaderboard,
other systems reported higher scores,
but direct comparisons are difficult:
they can use newer LLMs than those in our evaluation,
and some CyberGym vulnerability descriptions do not clearly distinguish
the intended vulnerability from other bugs in the same codebase.
Nevertheless, \sys is listed as a leading system on the leaderboard,
placing it among the state of the art
in vulnerability discovery and PoC generation.

\section{Discussion}
\label{s:discussion}

\PN{Interpreting \sys results.}%
Although \sys has discovered many vulnerabilities,
it cannot guarantee finding all vulnerabilities.
Completing a function--auditor pair
does not imply that the auditor found every relevant vulnerability.
Nevertheless, tracking completed pairs
reveals coverage gaps that guide further inspection.
\cc{LIKELY} and \cc{UNLIKELY} verdicts are not definitive,
but \validate reduced false positives
while retaining most true positives in our evaluation.
\sys confirms a candidate
only when \prove produces a replayable PoC artifact
verified by a correct bug oracle.
Conversely, a candidate without a PoC
is not necessarily a false positive,
as \prove is limited by time and LLM capabilities.

\PP{Reusing enriched code}%
Although the \codeEnrichmentAgent improves vulnerability discovery,
errors in enriched code can propagate to all agents that reuse it.
Incomplete enriched code is less problematic,
since agents can inspect the source code for missing information.
In contrast, incorrect enriched code
may mislead agents into overlooking genuine vulnerabilities
or reporting invalid candidates.
Repeating enrichment for the same function
and comparing the results could mitigate this,
but it increases LLM cost
and may reproduce the same errors.
Improving its reliability cost-effectively remains future work.

\PP{Depending on LLM capabilities}%
As an LLM-based agentic system,
\sys depends on the capabilities and costs of its underlying LLMs.
Although we used GPT-5.4 for all agents in the component evaluations,
assigning different LLMs to different agents
can improve effectiveness and cost efficiency.
In our experience, small LLMs such as GPT-5.4-mini
suffice for the \functionRankingAgent and \auditDispatchAgent,
whereas other agents in \scan and \validate
benefit from more capable but expensive LLMs.
For the \pocGeneratingAgent,
we prefer LLMs specialized for authorized cybersecurity research
when available,
as general-purpose LLMs can refuse PoC-generation requests
due to safety restrictions.

\PP{Threats to validity}%
To account for LLM nondeterminism,
we averaged results over three runs for each configuration,
but these repetitions do not fully characterize run-to-run variation.
GT matching used majority agreement among three LLM judges,
which reduces reliance on a single judgment
but does not eliminate shared errors.
Candidates describing previously unknown vulnerabilities
may also be counted as unmatched because they are absent from the GT,
which underestimates precision.
Despite post-cutoff target selection,
the LLMs may still have encountered
earlier versions of the target repositories during training.
Therefore, our results may not fully generalize
to unseen repositories.

\section{Related Work}
\label{s:relwk}

Beyond the LLM-based approaches in \autoref{s:background:llm},
this section reviews static analysis without LLMs,
fuzzing with and without LLMs,
and benchmarks for cybersecurity agents.

\PP{Static analysis}%
Static analysis has long been used to discover vulnerabilities.
For example, query-based tools~\cite{joern,han:queryx}
such as CodeQL~\cite{codeql} encode vulnerability conditions as queries
and execute them to identify potential vulnerabilities.
Other approaches infer correctness rules from existing implementations
and detect their violations,
such as inconsistent API usage in APISan~\cite{yun:apisan}
and semantic inconsistencies across file systems in Juxta~\cite{min:juxta}.
Analyses can also be tailored to specific vulnerability patterns,
such as use-after-compacting-GC, double-fetch, and cross-entry use-after-free
bugs~\cite{han:cgsan,xu:deadline,zhang:uafx}.
\sys incorporates these ideas into complementary auditors
that combine them with LLMs.

\PP{Fuzzing}%
Fuzzing has found many real-world vulnerabilities
by executing programs with generated or mutated inputs~\cite{manes:fuzzing,google:oss-fuzz}.
Prior work has improved fuzzing
with concolic execution~\cite{yun:qsym},
domain-specific input generation~\cite{xu:janus},
semantic bug detection~\cite{kim:hydra},
and directed exploration~\cite{boehme:aflgo,chen:hawkeye,kim:dafl}.
More recently, LLMs have also been applied to fuzzing
to infer input specifications~\cite{yang:kernelgpt},
solve path constraints~\cite{luo:concollmic,tu:cottontail},
and generate mutators, bug oracles, and coverage feedback~%
\cite{wang:bulbasaur,song:protocolguard,wong:statelens}.
\sys could adopt these techniques
to improve PoC generation in \prove.

\PP{Benchmarks for cybersecurity agents}%
CyberGym~\cite{wang:cybergym} evaluates vulnerability discovery
and PoC generation using tasks from ARVO~\cite{mei:arvo},
and CyberGym-E2E~\cite{shi:cybergym-e2e} extends it to patch generation.
Beyond PoC generation,
ExploitGym~\cite{wang:exploitgym} evaluates exploit generation
from vulnerability-triggering inputs,
while ExploitBench~\cite{lee:exploitbench} evaluates
progressively stronger exploitation capabilities on V8 vulnerabilities.
We used CyberGym to compare \sys with other systems
and constructed a separate dataset for component evaluations.

\section{Conclusion}
\label{s:conclusion}

We presented \sys,
an agentic system for repository-wide vulnerability discovery
that advances vulnerability candidates
from \scan through \validate and \prove.
\sys selects complementary auditors for each function.
Through code enrichment,
it constructs the cross-function context of each function once
and shares it with all auditors and \validate.
It also interleaves \scan, \validate, and \prove tasks by priority
to balance auditing more code against validating candidates.
We integrated \sys into the Windows CI/CD pipeline
and applied it to open-source projects, including the Linux kernel.
As a result, \sys discovered previously unknown vulnerabilities
that have been assigned \numCVE CVEs,
73.7\% of which are rated critical or high.
On CyberGym, it achieved a 91\% success rate
and ranked first on the leaderboard as of August 2026.
We also experimentally showed the effectiveness
of complementary auditors, code enrichment, and priority-based scheduling.
These results show that \sys makes repository-wide vulnerability discovery
with LLMs practical and scalable.

\bibliographystyle{IEEEtran}
\bibliography{p,agent,sslab,conf}
\newpage
\appendices

\section{LLM Token Usage for \autoref{t:eval:enrich-cost}}
\label{app:token-usage}
\begin{table}[h]
\centering
\caption{LLM token usage for the results in \autoref{t:eval:enrich}.}
\label{t:app:token-usage}
\scriptsize
\setlength{\tabcolsep}{3pt}
\begin{tabular}{@{}l|r|r@{}}
\toprule
\multicolumn{1}{c|}{\multirow{3}{*}[-1.8ex]{Stage / Component}}
  & \multicolumn{2}{c}{LLM Token Usage (in Millions)} \\
  & \multicolumn{2}{c}{(Total Input / Cached Input / Output)} \\
\cmidrule(l){2-3}
  & \multicolumn{1}{c|}{\sys} & \multicolumn{1}{c}{\sysNoEnrich} \\
\midrule
\rowcolor{stageFill}
\textbf{\prepare} & \textbf{60.3\:/\:55.4\:/\:0.3} & \textbf{60.3\:/\:55.4\:/\:0.3} \\
\rowcolor{stageFill}
\textbf{\schedule} & \textbf{55.2\:/\:3.3\:/\:10.5} & \textbf{55.2\:/\:3.3\:/\:10.5} \\
\quad$\llcorner$~\functionRankingAgent & 55.2\:/\:3.3\:/\:10.5 & 55.2\:/\:3.3\:/\:10.5 \\
\rowcolor{stageFill}
\textbf{\scan} & \textbf{2,780.0\:/\:2,350.1\:/\:74.7} & \textbf{1,065.1\:/\:863.2\:/\:18.6} \\
\quad$\vdash$~\codeEnrichmentAgent & 1,438.1\:/\:1,258.4\:/\:46.9 & N/A \\
\quad$\vdash$~\auditDispatchAgent & 27.9\:/\:9.6\:/\:0.2 & 21.9\:/\:6.6\:/\:0.1 \\
\quad$\vdash$~\generalAuditAgent & 878.0\:/\:724.1\:/\:18.2 & 787.0\:/\:651.4\:/\:13.8 \\
\quad$\vdash$~\variantAuditAgent & 201.0\:/\:166.6\:/\:4.8 & 127.0\:/\:102.5\:/\:2.6 \\
\quad$\llcorner$~\specializedAuditAgents & 235.1\:/\:191.5\:/\:4.5 & 129.3\:/\:102.7\:/\:2.1 \\
\rowcolor{stageFill}
\textbf{\validate} & \textbf{1,751.2\:/\:1,562.2\:/\:27.8} & \textbf{690.7\:/\:616.4\:/\:10.6} \\
\rowcolor{stageFill}
\textbf{\cc{Report}} & \textbf{115.9\:/\:75.6\:/\:14.5} & \textbf{60.1\:/\:37.8\:/\:7.8} \\
\midrule
\textbf{Total} & \textbf{4,762.6\:/\:4,046.6\:/\:127.8} & \textbf{1,931.4\:/\:1,576.2\:/\:47.9} \\
\bottomrule
\end{tabular}
\end{table}

\end{document}